\documentclass[oneside,a4paper,11pt]{article}

\newif\ifADlinenumbers
\ADlinenumberstrue

\makeatletter
\usepackage{geometry}

\usepackage[numbers,sort&compress]{natbib}
\usepackage{xcolor}

\usepackage{
amsmath   , amsthm    , pdfpages      , siunitx  ,
fancyhdr , newtxtext , tikz      , tikzpagenodes , graphicx ,
marvosym , diagbox   , multirow  , amssymb       , url      ,
xpatch   , caption   , subfigure , etoolbox      ,
booktabs , array     , makecell  , enumitem      ,
}
\usepackage{longtable}

\hyphenchar\font=-1
\graphicspath{{res/},{figs/},{figures/}}
\newcolumntype{P}[1]{p{#1}<{\raggedright}}
\setlist{nosep}
\setlist[enumerate]{label=(\arabic*)}

\AtBeginEnvironment{tabular}{\small }
\AtBeginEnvironment{tabular*}{\small }
\AtBeginEnvironment{tabularx}{\small }

\sfcode`.=1200
\sfcode`:=1200

\def\env@cases{%
  \let\@ifnextchar\new@ifnextchar
  \left\lbrace
  \def\arraystretch{1.2}%
  \array{@{~}l@{\quad}l@{}}%
}

\newcommand{\Nomenclature}{\section*{\normalsize Nomenclature}}
\newcommand{\cor}{{\rm (\Letter)}}

\usepackage{keyval}

\newcommand{\ADtitle}{Paper title: Preparation of papers for \textit{Astrodynamics}}
\newcommand{\ADauthor}{First A. Author$^{1}$, Second B. Author$^{2}$, and Third C. Author$^{3}$}
\newcommand{\ADaddress}{1. Business or academic affiliation of First A. Author, with city, post code, and country}
\newcommand{\ADemail}{Corresponding author's name and email address}
\newcommand{\ADabstract}{Abstract content}
\newcommand{\ADkeywords}{keywords content}

\define@key{ADkeys}{name}{\def\ADname{#1}}
\define@key{ADkeys}{title}{\def\ADtitle{#1}}
\define@key{ADkeys}{author}{\def\ADauthor{#1}}
\define@key{ADkeys}{address}{\def\ADaddress{#1}}
\define@key{ADkeys}{email}{\def\ADemail{#1}}
\define@key{ADkeys}{abstract}{\def\ADabstract{#1}}
\define@key{ADkeys}{keywords}{\def\ADkeywords{#1}}
\define@key{ADkeys}{url}{\def\ADurl{#1}}

\newcommand{\ADsetup}[1]{\setkeys{ADkeys}{#1}}

\fancypagestyle{plain}{%
  \fancyhf{}%
}

\renewcommand{\maketitle}{%
  \pagestyle{plain}%
  \parindent 0pt
  \begingroup
  {\bfseries\LARGE\ADtitle}\par
  \bigskip
  \ADauthor\par
  \bigskip
  {\itshape\hangafter1\hangindent 1.06em
    \def\sep{\par\hangafter1\hangindent 1.06em}%
    \ADaddress}\par
  \bigskip
  {\Letter\ \ADemail}\par
  \bigskip
  \textbf{Abstract}\\
  \ADabstract\par
  \bigskip
  \textbf{Keywords}\\
  {\def\sep{ ·\ \ }\ADkeywords}%
  \endgroup
  \parindent 1em
}

\newdimen\@ADtrantmpdimenA
\newdimen\@ADtrantmpdimenB
\newcount\@ADtrantmpcountA
\newcount\@ADtrantmpcountB

\newtoks\@ADtrantmptoksA

\def\@ADtranneedspace#1#2{\penalty-100\begingroup
\@ADtrantmpdimenB\pagegoal\advance\@ADtrantmpdimenB-\pagetotal
\ifdim #1>\@ADtrantmpdimenB\relax
\ifdim\@ADtrantmpdimenB>\z@\relax #2\fi%
\newpage%
\fi\endgroup}
\begingroup
\catcode`\Q=3
\long\gdef\@ifmtarg#1{\@xifmtarg#1QQ\@secondoftwo\@firstoftwo\@nil}
\long\gdef\@xifmtarg#1#2Q#3#4#5\@nil{#4}
\endgroup

\newcounter{biography}
\def\@ADBIOphotowidth{1in}  
\def\@ADBIOphotodepth{1.25in}  
\def\@ADBIOhangwidth{1.1in}  
\def\@ADBIOhangdepth{1in}  
                
\def\@ADBIOskipN{2\baselineskip}

\usepackage{hyperref}
\hypersetup{
CJKbookmarks       = true,
bookmarksnumbered  = true,
bookmarksopen      = true,
bookmarksopenlevel = 2,
unicode            = true,
colorlinks         = true,
breaklinks         = false,
pdfsubject         = {www.latexstudio.net},
}
\makeatother

\ADsetup{
title    = {Debris Tracing, Evolution, and Target Flux Assessment for Multiple LEO Satellite Fragmentations Considering Secondary Separation},
author   = {Yuxuan Guo$^{1}$, Yikang Yang$^{1}$\cor{},Yu Jiang$^{2}$, and Xiaotao Guo$^{2}$},
address  = {
  1. Faculty of Electronic and Information Engineering, Xi'an Jiaotong University, Xi'an 710049,  China. \sep
  2. Space Traffic Research Center, State Key Laboratory of Space System Operation and Control, Xi’an 710043, China \sep
},
email    = {yangyk74@xjtu.edu.cn},
abstract = {
  In recent years, the surge in large low Earth orbit (LEO) commercial communication constellations has led to more frequent breakup events. Focusing on the sequential appearance of cataloged debris from the YAOGAN 50 02 satellite between late August and mid-September 2026, this study develops an integrated analytical framework covering debris attribution, debris cloud generation and evolution, and flux assessment. Specifically, the concepts of momentum-weighted and kinetic-energy-weighted encounter intensities are introduced into the flux assessment. The primary objective is to address the attribution of successive breakup events for a single primary satellite across multiple epochs, while accounting for the secondary separation of debris. The attribution analysis identifies nine candidate separation events, three of which involve secondary separation; therefore, this effect must be explicitly considered during the debris attribution process.
  },
keywords = {
  breakup \sep secondary separation \sep backward propagation \sep momentum-weighted encounter intensity \sep kinetic-energy-weighted encounter intensity\\
},
}

\begin{document}

\maketitle  

\Nomenclature
\begin{center}
\begin{tabular}{|P{.45\linewidth}|P{.45\linewidth}|}
\hline
$\mu_E$ & Earth gravitational parameter ($\mathrm{km^3/s^2}$) \\
\hline
$R_E$ & Mean equatorial radius of the Earth ($\mathrm{km}$) \\
\hline
$J_2$ & Second zonal harmonic coefficient of the Earth's gravity field (dimensionless) \\
\hline
$C_D$ & Dimensionless drag coefficient \\
\hline
$A/m$ & Effective area-to-mass ratio ($\mathrm{m^2/kg}$) \\
\hline
$(\boldsymbol{r}_i,\boldsymbol{v}_i)$ & Position and velocity vectors of fragment $i$ in the common inertial frame ($\mathrm{km}$; $\mathrm{km/s}$ or $\mathrm{m/s}$) \\
\hline
$K_h(d_i)$ & Truncated three-dimensional Gaussian kernel evaluated at distance $d_i$ ($\mathrm{m^{-3}}$) \\
\hline
$\mathcal{H}_{i,\mathrm{kin}}$ & Relative translational kinetic-energy term of fragment $i$ ($\mathrm{J}$) \\
\hline
$I_{\mathrm{M}}$ & Momentum-weighted encounter intensity ($\mathrm{N/m^2}$) \\
\hline
$I_{\mathrm{K}}$ & Kinetic-energy-weighted encounter intensity ($\mathrm{W/m^2}$) \\
\hline
\end{tabular}
\end{center}

\section{Introduction}

In recent years, the proliferation of large commercial low Earth orbit (LEO) communication constellations, such as Starlink, has driven an exponential increase in the number of active satellites in LEO. This number is projected to increase by an order of magnitude over the next decade~\cite{qi2024dynamic}. This growth in active satellites substantially increases both the probability of collisions and the severity of collision-induced fragmentation events~\cite{zhang2023self}, because the resulting debris will threaten a larger number of objects~\cite{lifson2022many,liu2026spacecraft,wang2021dynamic,wu2023catastrophic}. Studies indicate that even when conjunction events between satellites within the same constellation are ignored, the probability of conjunction between two orbiting satellites remains considerably high in scenarios involving multiple large satellite constellations at specific LEO altitudes~\cite{alfano2020leo}.

As of January 16, 2026, according to statistical estimates from the European Space Agency (ESA) Space Debris Office, approximately 2 million debris objects measuring 1–10 cm and 140 million measuring 1 mm–1 cm are currently in Earth orbit~\cite{ESA_Space_Environment_2026}. As the debris population continues to grow, future collisions among debris, defunct satellites, and operational satellites could trigger a chain reaction that gradually envelops Earth and renders future space launches impossible—a scenario known as the Kessler syndrome~\cite{kessler2010kessler,wang2022research}. As human space activities become increasingly frequent, the number of space fragmentation events is increasing. Source tracing, evolution modeling, and risk assessment of debris from LEO satellite fragmentation events have thus become urgent issues to be addressed in space traffic management.

YAOGAN-50 02, a satellite in LEO, sequentially released debris objects that were subsequently cataloged in late August–early September 2026 and in mid-September . With a publicly reported orbital inclination of approximately 142°, YAOGAN-50 02 (NORAD ID: 68196) is classified as a retrograde LEO object. The earliest public debris-cataloging records cover August 30–September 3 and September 17–23, 2026, listing 62 cataloged objects in total.

Limited space observation resources often preclude the real-time detection of breakup events. Consequently, the backward propagation method is typically prioritized to determine the epoch and location of such events. It should be noted, however, that newly formed debris may originate from one or more breakup events. The classification of debris clusters associated with different parent orbits has been extensively studied in the literature. Various orbital similarity functions expressed in terms of Keplerian elements have been proposed, such as the D-criteria and proper elements. Dimare et al.~\cite{Dimare2019InOrbit} conducted a comparative study on the D-criteria, minimum orbital intersection distance, and nodal distance to evaluate the similarity between different orbits; their results demonstrated the highest efficacy for the criterion proposed by Southworth and Hawkins. Celletti et al.~\cite{Celletti2022ProperElements,Celletti2021Reconnecting} utilized proper elements to distinguish debris clusters in Medium Earth Orbit (MEO) and Geostationary Earth Orbit (GEO), employing normal form theory to identify quasi-invariants of the reduced Hamiltonian system. Muciaccia et al.~\cite{MUCIACCIA2025875} utilized mean Keplerian orbital elements to search for breakup events in the LEO region over time scales of several months to several years, identifying debris families through filtering and pruning, and subsequently matching unknown debris to their parent objects. However, for space debris in LEO, the relatively high atmospheric density renders atmospheric drag perturbation a crucial factor in orbital evolution. Such dissipative perturbations pose a significant obstacle to exploring suitable integrals in the LEO region~\cite{Liu2023DeterminingOrigins}.

Furthermore, Mahiro et al.~\cite{TANAHASHI2024449} proposed a method to associate in-situ-measured submillimeter debris with their parent breakup bodies. This method estimates the orbital parameters (inclination, right ascension of the ascending node, and nodal precession rate) of breakup objects by fitting a geocentric declination model. Existing studies, however, have focused exclusively on distinguishing debris from different breakup events of distinct parent satellites. For multiple breakup events involving the same parent satellite, differentiating debris from different events based on orbital elements is challenging because the parent bodies are identical. Moreover, current research has not yet considered the secondary separation of debris after the initial breakup.

The subject of this study, the YAOGAN-50 02 satellite, remained fully operational after cataloged debris associated with it appeared in public data. According to public observation records, no significant perturbations were detected in its orbital elements. Furthermore, source-tracing calculations in this study indicate that the parent satellite and the 62 cataloged debris objects could not be traced to a common or proximal physical location at any shared epoch; indeed, for certain debris objects, the backward propagated positions remained distant from the parent satellite throughout the backward propagation process. Consequently, YAOGAN-50 02 may have undergone multiple breakup events at distinct times. Accordingly, this study primarily addresses the source-tracing of successive, multi-epoch breakup events of a single parent satellite, with consideration of secondary debris separation. Based on the source-tracing analysis, we propose the following explanation for the breakup events: impacts by meteoroids or small debris caused progressive damage to the satellite’s surface coating, ultimately resulting in multiple non-catastrophic debris release events. While this explanation is physically plausible, it has not yet been directly confirmed by observation.

The remainder of this paper is organized as follows. Section~2 introduces the attribution problem for the YAOGAN 50 02 satellite and its 62 cataloged debris. Section~3 details the candidate events derived from the attribution analysis and presents numerical simulations of debris cloud generation and evolution. Building upon the evolution results from Section~3, Section~4 designates two real satellites as target spacecraft and conducts a debris flux assessment. Finally, Section~5 summarizes the main conclusions.

\section{Orbital Backtracking of Cataloged Space Debris}

\subsection{Data collection and organization}

This study utilizes the publicly available dataset from \url{https://www.satcat.com/}. The primary satellite of YAOGAN 50-02 is assigned the catalog number 68196. The cataloged debris consists of 43 objects (catalog numbers spanning 100564 to 100606) and 19 objects (catalog numbers spanning 100803 to 100821). Both sets have non-sequential numbering, yielding a total of 62 fragments. For the primary satellite, 116 historical Two-Line Elements (TLEs) were queried, spanning from August 14, 2026, 23:39:32.413257 UTC to September 24, 2026, 23:52:53.889899 UTC, with a maximum interval of 20.794 hours between adjacent epochs. Additionally, 301 unique historical orbit records of the debris were retrieved to perform the source-tracing computation. The backward tracing was initialized at August 14, 2026, 23:39:32.413257 UTC. For each cataloged fragment, the search endpoint was defined as the epoch of its earliest archived TLE, with the latest endpoint among all fragments being September 23, 2026, 09:23:48.037356 UTC. Consequently, a total of 62×61/2=1,891 fragment pairs were generated for pairwise analysis.

This study employs SGP4 to compute TEME position and velocity vectors at the encoded epoch of each TLE, which are then transformed into a unified GCRS inertial frame. Cowell integration is subsequently initialized from this state. The semi-major axis and angular elements derived from state transformations are rigorously evaluated according to the osculating two-body definition. Notably, mean motion is utilized solely to establish a repeatable orbital scale for effective drag parameter estimation.
\begin{align}
a = \left(\frac{\mu}{n^2}\right)^{1/3}, \quad n = \frac{2\pi \cdot N}{86400} \label{eq1}
\end{align}
where \(a\) is the semi-major axis derived from the TLE mean motion (\(\mathrm{km}\)), which differs from the instantaneous osculating semi-major axis; \(\mu_E\) is the Earth gravitational parameter (\(\mathrm{km}^3/\mathrm{s}^2\)); \(n\) is the mean angular velocity (\(\mathrm{rad/s}\)); and \(N\) is the numerical value of the TLE mean motion (\(\mathrm{rev/day}\)).Both the source tracing and subsequent flux calculation compare the states in the same inertial coordinate system.

Long-arc back-propagation of debris from different historical TLEs of the primary satellite would introduce reference trajectory discrepancies into the debris distances, as the primary satellite's orbital elements cannot be assumed constant. To address this, this study computes local short-arc trajectories using the DOP853 integrator~\cite{barrio2008performance,11738587} from each of the 116 primary satellite TLEs, and subsequently blends adjacent arcs via quintic (fifth-order) weighting. The weighting functions and the resulting position and velocity are given by:
\begin{align}
s(u) &= 6u^5 - 15u^4 + 10u^3 \label{eq2}
\end{align}
where \(s\) denotes a dimensionless blending weight, and \(u\) represents the normalized time between two adjacent primary satellite TLE anchor points. Specifically, \(u\) is defined as the time difference from the current epoch to the left anchor point divided by the time interval between the two anchor points, taking values between 0 and 1.

velocity are given by:
\begin{align}
\boldsymbol{r} &= (1 - s)\boldsymbol{r}_L + s\boldsymbol{r}_R \label{eq3}
\end{align}
where \(\boldsymbol{r}\) is the shared primary satellite reference position vector (km), and \(\boldsymbol{r}_L\) and \(\boldsymbol{r}_R\) denote the position vectors (km) obtained by locally integrating from the left and right historical anchor points to the same epoch, respectively.
\begin{align}
\boldsymbol{v} &= (1 - s)\boldsymbol{v}_L + s\boldsymbol{v}_R + \dot{s}(\boldsymbol{r}_R - \boldsymbol{r}_L) \label{eq4}
\end{align}
where \(\boldsymbol{v}\) is the shared primary satellite velocity vector (\(\mathrm{km/s}\)), and \(\boldsymbol{v}_L\) and \(\boldsymbol{v}_R\) denote the velocities of the two local solutions at the same epoch (\(\mathrm{km/s}\)). The derivative incorporates the conversion between normalized time and physical time.

The derivative term of the weighting function in the velocity equation is essential for position-velocity compatibility, enabling the spline to achieve second-order continuity. Extrapolation beyond the historical temporal coverage is strictly prohibited. All cataloged debris are evaluated using the same interpolation function to ensure they are compared against a consistent primary satellite state (position and velocity), thereby mitigating errors introduced by backward propagation from different historical TLEs of the primary satellite. For the primary satellite, a drag coefficient (\(C_d\)) of 2.2 is adopted, with an area-to-mass ratio of \(14.304 / 1500 = 0.009536 \text{ m}^2/\text{kg}\). The effective area of \(14.304 \text{ m}^2\) is derived from the Radar Cross Section (RCS).

\subsection{Dynamics Model of Space Debris}
\begin{align}
\ddot{\boldsymbol{r}} = -\frac{\mu \boldsymbol{r}}{r^3} + \boldsymbol{a}_{J2} + \boldsymbol{a}_{D} + \boldsymbol{a}_{Sun} + \boldsymbol{a}_{Moon} \label{eq5}
\end{align}
where \(\boldsymbol{r}\) is the Earth-centered inertial (ECI) position vector, and \(r\) denotes its magnitude. The terms \(\boldsymbol{a}_{J_2}\), \(\boldsymbol{a}_D\), \(\boldsymbol{a}_{Sun}\), and \(\boldsymbol{a}_{Moon}\) represent the acceleration vectors due to the Earth's second-order zonal harmonic, atmospheric drag, solar differential gravity, and lunar differential gravity, respectively, with all accelerations expressed in \(\mathrm{km/s^2}\).

This study employs consistent dynamical models for both orbit tracing and evolution, incorporating central gravity, Earth's \(J_2\) perturbation, a co-rotating static exponential atmospheric drag model, and lunisolar third-body perturbations. The positions of the Sun and Moon are determined using analytical approximations of existing ephemerides. Furthermore, the \(J_2\) perturbation is approximated to act along the fixed Earth rotation axis.

\begin{table}[h!]
\centering
\caption{Unified dynamical parameters}
\begin{tabular}{ll}
\toprule
Parameter & Value and Unit \\
\midrule
\(\mu_E\) & \(398600.4418 \text{ km}^3/\text{s}^2\) \\
\(R_E\) & \(6378.137 \text{ km}\) \\
\(J_2\) & \(1.08262668 \times 10^{-3}\) \\
\(\omega_E\) & \(7.2921150 \times 10^{-5} \text{ rad/s}\) \\
\(C_d\) & \(2.2\) \\
\(\mu_{Sun} / \mu_{Moon}\) & \(1.32712440018 \times 10^{11} / 4902.800066 \text{ km}^3/\text{s}^2\) \\
AU & \(149597870.7 \text{ km}\) \\
Primary satellite A/m & \(0.009536 \text{ m}^2/\text{kg}\) \\
Debris reentry altitude & \(120 \text{ km}\) \\
\bottomrule
\end{tabular}
\label{tab1}
\end{table}

\begin{align}
\boldsymbol{a}_{J2} &= \frac{3 J_2 \mu R_E^2}{2 r^5} \left[ x\left(5 \frac{z^2}{r^2} - 1\right), y\left(5 \frac{z^2}{r^2} - 1\right), z\left(5 \frac{z^2}{r^2} - 3\right) \right]^T \label{eq6}
\end{align}
where \(J_2\) is the dimensionless second zonal harmonic coefficient, and \(R_E\) is the Earth's reference equatorial radius (km); \(x\), \(y\), and \(z\) are the components of the position vector in the model-fixed coordinate system (km), and \(r\) is the geocentric distance (km).
\begin{align}
\boldsymbol{v}_{\mathrm{rel}} = \boldsymbol{v} - \boldsymbol{\omega} \times \boldsymbol{r}, \quad \boldsymbol{a}_{\mathrm{D}} = -\frac{1}{2} C_{\mathrm{d}} \frac{A}{m} \rho_{\mathrm{atm}} \|\boldsymbol{v}_{\mathrm{rel}}\| \boldsymbol{v}_{\mathrm{rel}} \label{eq7}
\end{align}
where \(\boldsymbol{v}_{\mathrm{rel}}\) is the velocity relative to the co-rotating atmosphere, \(\boldsymbol{v}\) is the inertial velocity, \(\boldsymbol{\omega}\) is the Earth's rotation angular velocity vector (\(\mathrm{rad/s}\)), and \(\boldsymbol{r}\) is the position vector; \(\boldsymbol{a}_{\mathrm{D}}\) is the drag acceleration, \(C_{\mathrm{d}}\) is the dimensionless drag coefficient, \(A\) is the effective cross-sectional area (\(\mathrm{m^2}\)), \(m\) is the mass (\(\mathrm{kg}\)), \(A/m\) is the area-to-mass ratio (\(\mathrm{m^2/kg}\)), and \(\rho_{\mathrm{atm}}\) is the atmospheric density (\(\mathrm{kg/m^3}\)).
\begin{align}
\boldsymbol{a}_b &= \mu_b \left( \frac{\boldsymbol{r}_b - \boldsymbol{r}}{|\boldsymbol{r}_b - \boldsymbol{r}|^3} - \frac{\boldsymbol{r}_b}{|\boldsymbol{r}_b|^3} \right), \quad b \in \{\text{Sun}, \text{Moon}\} \label{eq8}
\end{align}
where \(\boldsymbol{a}_b\) is the third-body differential gravitational acceleration vector (\(\mathrm{km/s^2}\)), with the subscript \(b\) denoting either the Sun or the Moon; \(\mu_b\) is the gravitational parameter of the respective celestial body (\(\mathrm{km^3/s^2}\)), \(\boldsymbol{r}_b\) is its geocentric position vector (\(\mathrm{km}\)), and \(\boldsymbol{r}\) is the geocentric position of the object of interest (\(\mathrm{km}\)). The second term in the brackets subtracts the third-body acceleration acting on the Earth's center itself.

The static atmospheric density is modeled using an exponential model:
\begin{align}
\rho_{\mathrm{atm}}(h_{\mathrm{atm}}) = \rho_0 \exp\left(-\frac{h_{\mathrm{atm}} - h_0}{H}\right) \label{eq9}
\end{align}
where \(\rho_{\mathrm{atm}}\) is the atmospheric density (\(\mathrm{kg/m^3}\)), \(h_{\mathrm{atm}}\) is the geometric altitude relative to the model Earth radius, \(h_0\) is the reference altitude of the current segment, \(\rho_0\) is the reference density at this altitude, and \(H\) is the scale height of the segment.

The parameters for the exponential atmospheric density model are adopted from Table~8-4 in Ref.~\cite{2013Errata}. Above 1000 km, the density decays exponentially with a constant scale height of 268 km. 

Let \(B = C_d A / m\). This study adopts an effective area-to-mass ratio consistent with the numerical dynamical model, which is estimated from variations in the mean motion derived from multiple-epoch TLEs of the same object. This approach ensures consistency between the drag parameters and the employed atmospheric density model. Since the BSTAR parameter in TLEs is an empirical fitting parameter for SGP4, directly converting it into an area-to-mass ratio for use in alternative dynamical models may introduce model mismatch errors. For debris with insufficient historical observations or those failing the screening process, a uniform baseline of \(A/m = 0.020\ \mathrm{m}^2/\mathrm{kg}\) is adopted. This avoids relying on individual estimates that lack sufficient observational constraints. It should be noted that this baseline is a modeling assumption rather than an empirical result. Consequently, the effective area-to-mass ratio should be interpreted as an equivalent drag parameter under the current model rather than a precise measurement of the true geometric area-to-mass ratio.

For each TLE, the semi-major axis decay rate per unit \(B\) is estimated using 24 equally spaced SGP4 states over one orbital revolution, with trapezoidal integration applied across the time epochs. Based on the energy relation \(da/dt = (2a^2/\mu) \mathbf{v} \cdot \mathbf{a}_D\), we obtain:
\begin{align}
g(t) = \left\langle -\rho_{\mathrm{atm}} \frac{a^2}{\mu_E} \|\boldsymbol{v}_{\mathrm{rel}}\| (\boldsymbol{v} \cdot \boldsymbol{v}_{\mathrm{rel}}) \right\rangle, \quad \frac{\mathrm{d}a}{\mathrm{d}t} = B \cdot g(t) \label{eq10} 
\end{align}
where \(g\) is the orbital-averaged rate of change of the semi-major axis corresponding to a unit effective drag parameter, \(t\) is time, and the angle brackets denote the average over 24 equally spaced time states within one orbit. Under consistent SI units, the unit of \(g\) is \(\mathrm{kg/(m\cdot s)}\), and multiplying by \(B\) yields a unit of \(\mathrm{m/s}\).
\begin{align}
I(t) &= \int_{t_0}^{t} g(\tau) \, d\tau, \quad a(t) = a_0 + B \cdot I(t) \label{eq11}
\end{align}
where \(I\) is the unit drag decay rate, and \(a_0\) is the reference semi-major axis.

The fitting utilizes a \texttt{soft\_l1} robust loss function with a scaling factor of 0.1 km to simultaneously estimate \(a_0\) and a constant \(B\). For a given object identifier, the dataset must contain at least three epochs spanning a minimum interval of two days, and the variation in the integrated factor must exceed a threshold of 0.001 km. The initial value \(a_0\) is constrained to within \(\pm 20\) km of the first observed value, and the search interval for \(B\) is set to \([0, 22]\ \mathrm{m}^2/\mathrm{kg}\). A solution is accepted if the solver successfully converges, \(B\) falls within the range of \(0.00022\) to \(22\), and the root-mean-square (RMS) of the semi-major axis residuals is less than 0.5 km. Otherwise, the object defaults to the baseline value of \(A/m = 0.020\ \mathrm{m}^2/\mathrm{kg}\). Of the 62 objects, 54 met the usability criteria, and the resulting effective area-to-mass ratios are detailed in Appendix Table~\ref{tab:appendix_direct_traceback}.

Orbit tracing and evolution are performed using the DOP853 8th-order explicit adaptive integrator. For large-scale propagation, a compiled loop based on the same DOP853 coefficients and error estimation is employed. The relative tolerance for backward integration is set to \(2 \times 10^{-13}\), with absolute tolerances of \(10^{-10}\) km for position and \(10^{-13}\) km/s for velocity, and a maximum step size of 60 s. Trajectories are stored at 30 s intervals. The distance minima are first identified at a 60 s resolution, followed by refinement using position-velocity-compatible Hermite interpolation and local numerical short-arc refinement. Extrapolation beyond the interpolation support range is strictly prohibited.

For each debris piece, the time-varying distance curve relative to the primary satellite is first computed. A bounded one-dimensional minimization is then applied near the identified local minima to refine the time of closest approach, with a time tolerance of 0.001 s. For each piece of debris, at least three distance minima are retained. These include minima falling within 0.05 km of the absolute minimum distance, as well as those where the distance to the primary satellite is within 10 km and the relative velocity is within 500 m/s. This strategy prevents the omission of potentially significant close-approach events that might be missed if only a single minimum were considered.

\subsection{Orbit Tracing of Initial Breakup Debris}

The publicly available states of the primary satellite and cataloged debris are backward-propagated using the dynamical model. A distance minimum between the primary satellite and one or more debris pieces occurring at the same epoch may indicate a breakup event. Furthermore, if a unique minimum distance between the primary satellite and all cataloged debris exists at the same epoch, it is highly probable that only a single breakup occurred. 

For each debris piece, all resolvable distance minima \(d_i(t)\) relative to the primary satellite are independently identified, and the corresponding times and relative velocities \(u_i(t)\) are recorded. For a candidate set \(S\), distance calculations must be referenced to a common UTC time; minima from different debris pieces occurring at different times cannot be grouped into a common cluster. The average distance \(\bar{d}_S(t)\) and total distance \(D_S(t)\) of a set share the same extremum time, and the average distance facilitates normalized comparisons across different debris sets.
\begin{align}
d_i(t) = \|\boldsymbol{r}_i(t) - \boldsymbol{r}_{\mathrm{M}}(t)\|, \quad u_i(t) = \|\boldsymbol{v}_i(t) - \boldsymbol{v}_{\mathrm{M}}(t)\| \label{eq12} 
\end{align}
where \(d_i\) is the instantaneous distance from the \(i\)-th debris to the primary satellite (\(\mathrm{km}\)), and \(u_i\) is the magnitude of its relative velocity with respect to the primary satellite (\(\mathrm{km/s}\)); \(\boldsymbol{r}_i\) and \(\boldsymbol{v}_i\) denote the geocentric position and velocity of the debris at the same epoch \(t\), respectively, and \(\boldsymbol{r}_{\mathrm{M}}\) and \(\boldsymbol{v}_{\mathrm{M}}\) represent the shared primary satellite reference.
\begin{align}
D_S(t) = \sum_{i \in S} d_i(t), \quad \bar{d}_S(t) = \frac{D_S(t)}{|S|}, \quad t^* = \arg\min_{t \in W_S} \bar{d}_S(t)\label{eq13}
\end{align}
where \(S\) is the set of debris members to be tested, and \(i\) is its member index. \(D_S\) is the sum of the distances from all debris to the primary satellite at the same epoch \(t\) (\(\mathrm{km}\)), and \(\bar{d}_S\) is the average distance normalized by the number of debris (\(\mathrm{km}\)), with the vertical bars enclosing the set denoting the number of debris. Here, \(t^*\) is the candidate epoch within this window at which the average distance is minimized, and \(\arg\min\) denotes the argument that minimizes the objective function.

\(W_S\) is defined as the intersection of the valid back-propagation time windows for all debris, and its endpoint is no later than the earliest archived state of any debris. In addition to the mean value, the maximum distance from any debris in the set to the primary satellite, the set diameter, and the relative velocity should also be considered.The pairwise distance between debris, \(d_{ij}(t)=\lvert r_i(t)-r_j(t)\rvert\), is used to identify potential evidence of secondary separation; this metric is distinct from the debris--primary-satellite distance.

When the mean orbital motions differ, the debris and the primary satellite repeatedly approach each other in along-track phase, imparting pronounced periodicity to the distance curve. A single local minimum that is lower than its adjacent minima does not necessarily confirm that the corresponding point is the exact location of the breakup event.In this study, a total of 21,817 distance minima associated with individual debris are retained; these minima must be screened by jointly integrating time, position, and velocity information.

To address the attribution problem of determining which debris originate from the same breakup event, this study analyzes a 60 s time grid and all epochs corresponding to individual debris distance minima with distances no greater than 100 km. For each epoch, all debris that simultaneously lie within the neighborhood of the primary satellite are identified for six proximity radii (1, 5, 10, 25, 50, and 100 km), and the mean distance is then refined at the common epoch.This procedure imposes no preset upper limit on the number of debris and no hard filtering thresholds on the pairwise distance or velocity of debris pairs. Inspection of 56,852 epochs and 106 near-valley samples reveals that at most two debris simultaneously satisfy the 100 km proximity criterion; the minimum sampled distance of the third-closest debris is 108.479816 km. This indicates that, under the current time window, trajectory model, and limited search resolution, no valid case of three debris originating from the same breakup event is identified. However, this does not justify concluding that no breakup events involving three or more debris exist in the actual physical scenario.

The final calculation yields a total of 67 candidate breakup event points, comprising 62 single-debris candidates and 5 dual-debris candidates. The best single-debris candidate (ID: 100578) is located 12.600725 km from the primary satellite, with a relative velocity of 669.134 m/s at approximately 2026-08-16 22:51:25.123; the corresponding mean distance of the best dual-debris candidate (IDs: 100581/100583) is 62.722397 km. Candidate overlap is permitted, and the number of candidate entries does not equal the number of actual breakup events.

\begin{figure}[h!t]
  \centering
  \includegraphics[width=.8\linewidth]{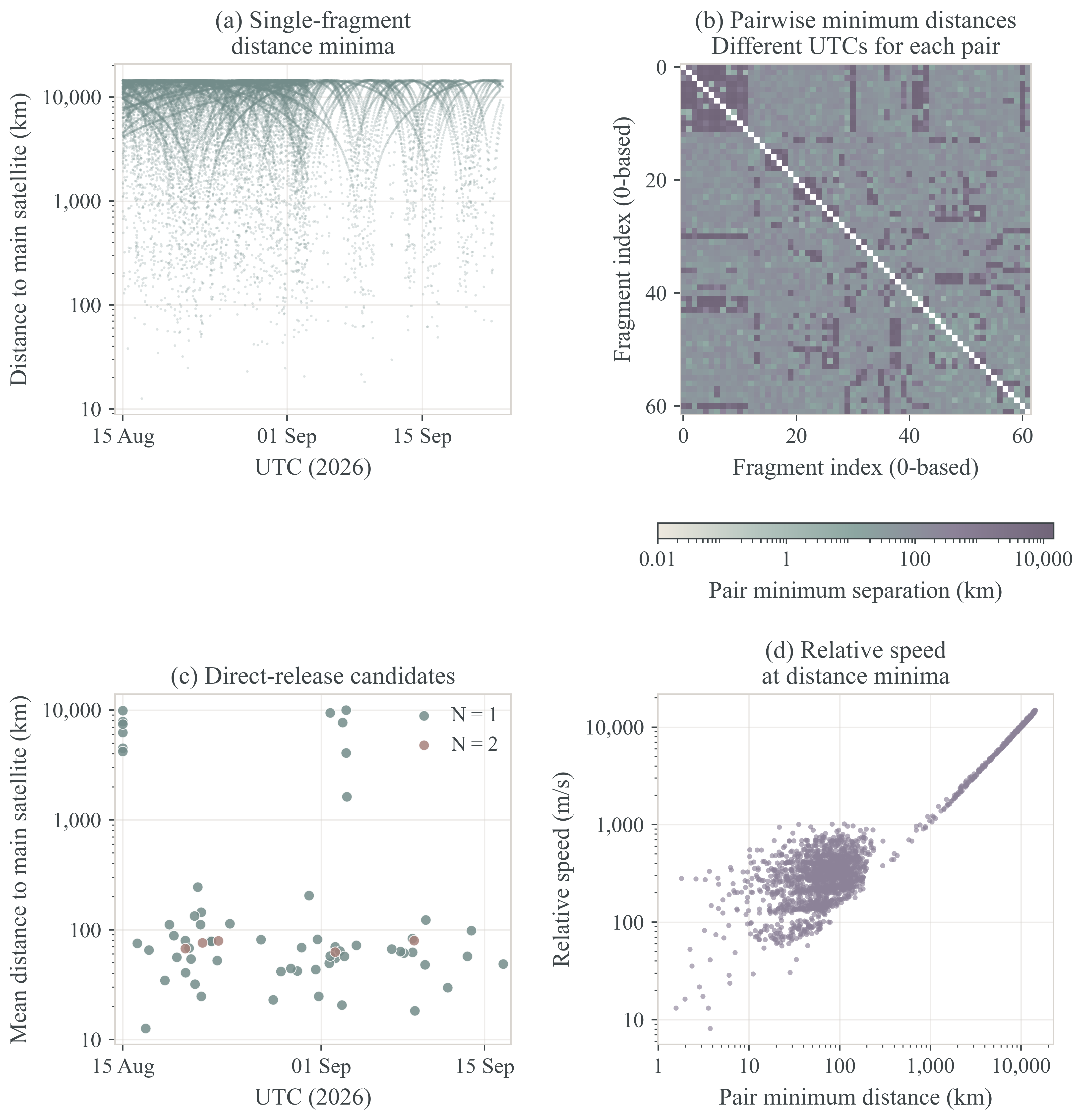}
  \caption{Overview of the multi-minimum search and candidate for the 62 debris objects.}
  \label{fig:multievent_search_overview}
\end{figure}

Subplot (a) presents multiple distance minima for each debris object, reflecting the periodicity of the relative orbital motion. Subplot (b) presents a heatmap of the minimum distances for 1,891 debris pairs; the epoch at which the minimum distance occurs generally varies across grid points. Subplot (c) shows the direct candidates grouped by the number of members. In the current results, only single-debris or dual-debris cases are found to share a common breakup epoch. Subplot (d) illustrates the pairwise distances and relative velocities of debris pairs.

\begin{figure}[h!t]
  \centering
  \includegraphics[width=.8\linewidth]{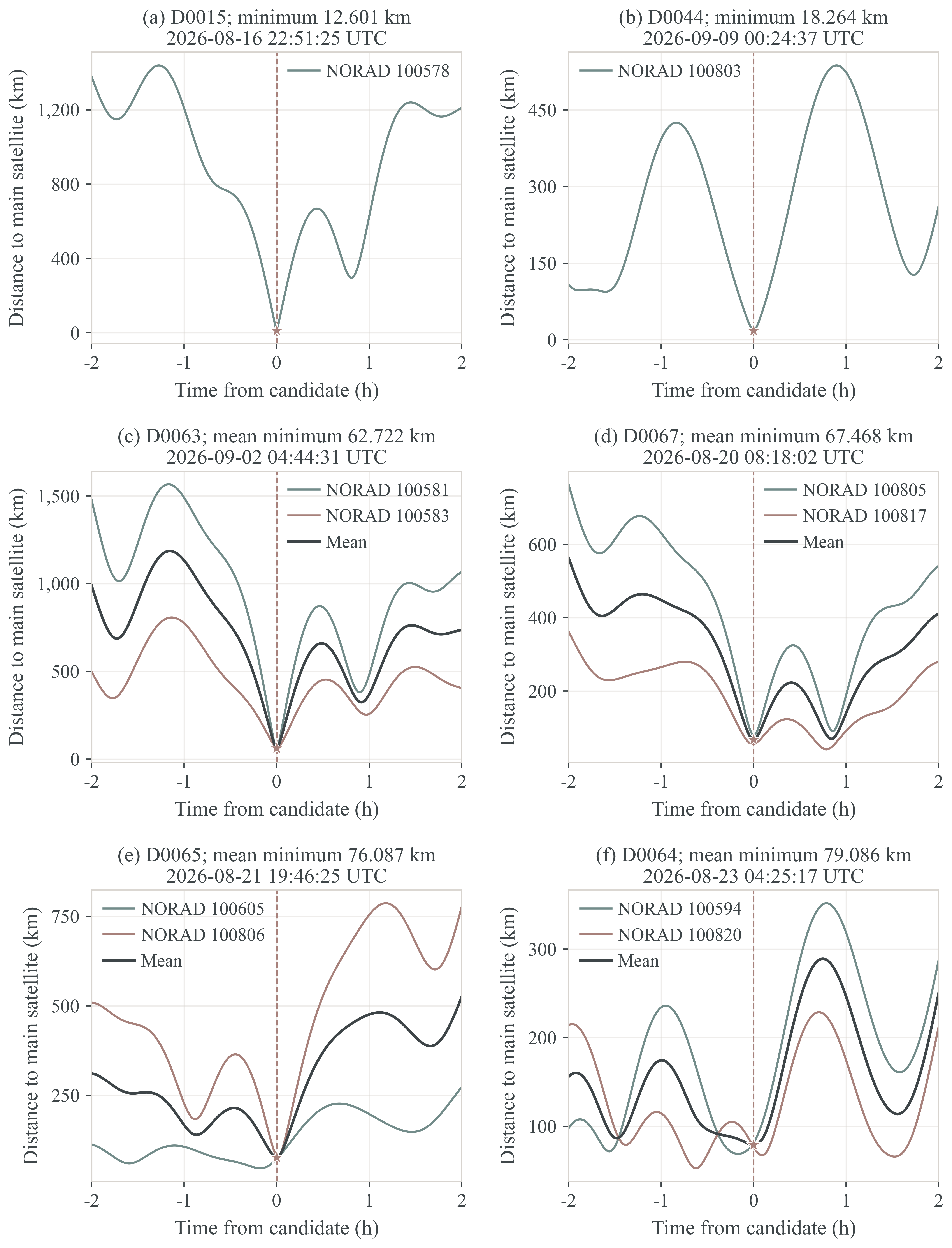}
  \caption{Common UTC distance curves of representative direct candidates.}
  \label{fig:direct_candidate_distance_curves}
\end{figure}

-\subsection{Orbit Tracing of Secondary Separation Debris}

To explain the phenomenon noted above, in which the distance from some individual debris to the primary satellite remains large after back-propagation, we consider the possibility of secondary separation during the breakup process and propose the following hypothesis: cataloged debris may remain connected by thin-film coatings or structural linkages when first detaching from the primary satellite and separate only at a later stage. Consequently, back-propagating individual child debris alone cannot necessarily trace their origin back to the primary satellite.In this study, we first identify the distance minima between child debris, then construct a hypothetical parent state at the corresponding epoch from the mass fractions, and back-propagate this hypothetical parent to earlier epochs to examine its approach to the original primary satellite.This model evaluates only the dynamical feasibility and does not account for factors such as connection tension, rotational motion, material fracture, or separation energy in the simulation.

\begin{align}
\boldsymbol{r}_{\mathrm{P}} = \sum_{k=1}^{N_{\mathrm{ch}}} w_k \boldsymbol{r}_k, \quad \boldsymbol{v}_{\mathrm{P}} = \sum_{k=1}^{N_{\mathrm{ch}}} w_k \boldsymbol{v}_k, \quad \sum_{k=1}^{N_{\mathrm{ch}}} w_k = 1 \label{eq14} 
\end{align}
where \(\boldsymbol{r}_{\mathrm{P}}\) and \(\boldsymbol{v}_{\mathrm{P}}\) are the constructed position (\(\mathrm{km}\)) and velocity (\(\mathrm{km/s}\)) of the hypothetical parent body at the epoch of secondary separation, with the subscript \(\mathrm{P}\) denoting the parent body; \(N_{\mathrm{ch}}\) is the number of observed child debris, and \(\boldsymbol{r}_k\) and \(\boldsymbol{v}_k\) are the states of the \(k\)-th child debris at this same epoch.

The mass fraction is defined as \(w_k = m_k / \sum_j m_j\).For the attribution of secondary separation, we first identify the epoch and relative geometry at which a pair of debris most closely approaches, and then use this epoch as a search hypothesis to back-propagate and verify whether they could originate from a common parent body.The candidate initial conditions for debris pairs are specified as follows: the inter-debris distance does not exceed 5~km, the relative velocity is no greater than 300~m/s, the minimum distance occurs within the search interval rather than at its endpoints, and the candidate initial epoch is at least one day after the start of the attribution back-propagation.This one-day buffer is designed to reserve an adequate computation span for parent body back-propagation, preventing candidates from being too close to the search start point to allow a sufficient back-propagation interval. Notably, this buffer does not imply an assumption that debris must remain connected for one day after detachment.The geometric search yields 22 qualified minima distributed among 17 debris pairs. For each pair, only its optimal minimum is retained for the final analysis.The total mass of the hypothetical parent body is entirely derived from the observed child debris, and no additional uncataloged mass or impulse is introduced.

\begin{table}[h!]
\centering
\caption{All screening criteria and parameters for parent body search}
\begin{tabular}{l p{0.7\linewidth}}
\toprule
Parameter & Value or Condition \\
\midrule
Mass fraction \(w_1\) & \(0.25, 0.50, 0.75\); \(w_2 = 1 - w_1\) \\
Parent body area-to-mass ratio \(A/m\) & \(0.002, 0.020, 0.200, 2.000 \text{ m}^2/\text{kg}\); \(C_d = 2.2\) \\
Computation cases & \(17 \times 3 \times 4 = 204\) parent body trajectories \\
Third debris expansion & Distance to the candidate initial condition center \(\le 5\) km, and distance to each original debris \(\le 5\) km, relative velocity \(\le 300\) m/s \\
\bottomrule
\end{tabular}
\label{tab:parent_body_search_params}
\end{table}

The third-debris expansion test failed in all 1,020 cases. The closest third debris, observed during the P11-related check, remained 20.604894 km from the center of the candidate initial conditions. Importantly, this result indicates that, under the current screening assumptions, no cases were found in which three or more debris undergo secondary separation from a common parent body. The screening criteria favor compact separations with relatively low relative velocities, and may therefore overlook scenarios involving larger errors, varying mass fractions, distinct separation epochs, or more complex processes. Consequently, it cannot be conclusively asserted that three or more cataloged debris do not undergo secondary separation from a common parent body in the actual physical scenario.

The computed results for the 17 pairs of child debris are provided in Appendix Table~\ref{tab:appendix_parent_solutions}. Among these, the parent body of P17 is closest to the primary satellite, at a distance of 4.560291 km with a relative velocity of 252.917 m/s. The corresponding distance and relative velocity for P09 are 16.280610 km and 335.576 m/s, respectively, while those for P02 are 26.564663 km and 198.701 m/s. Although the child debris in pairs such as P01, P03, P04, P06, P07, P11, P12, and P14 approach each other, their parent bodies remain thousands to tens of thousands of kilometers away from the primary satellite. This indicates that the convergence of child debris does not necessarily imply an origin from a common parent body.

\begin{figure}[h!t]
  \centering
  \includegraphics[width=.8\linewidth]{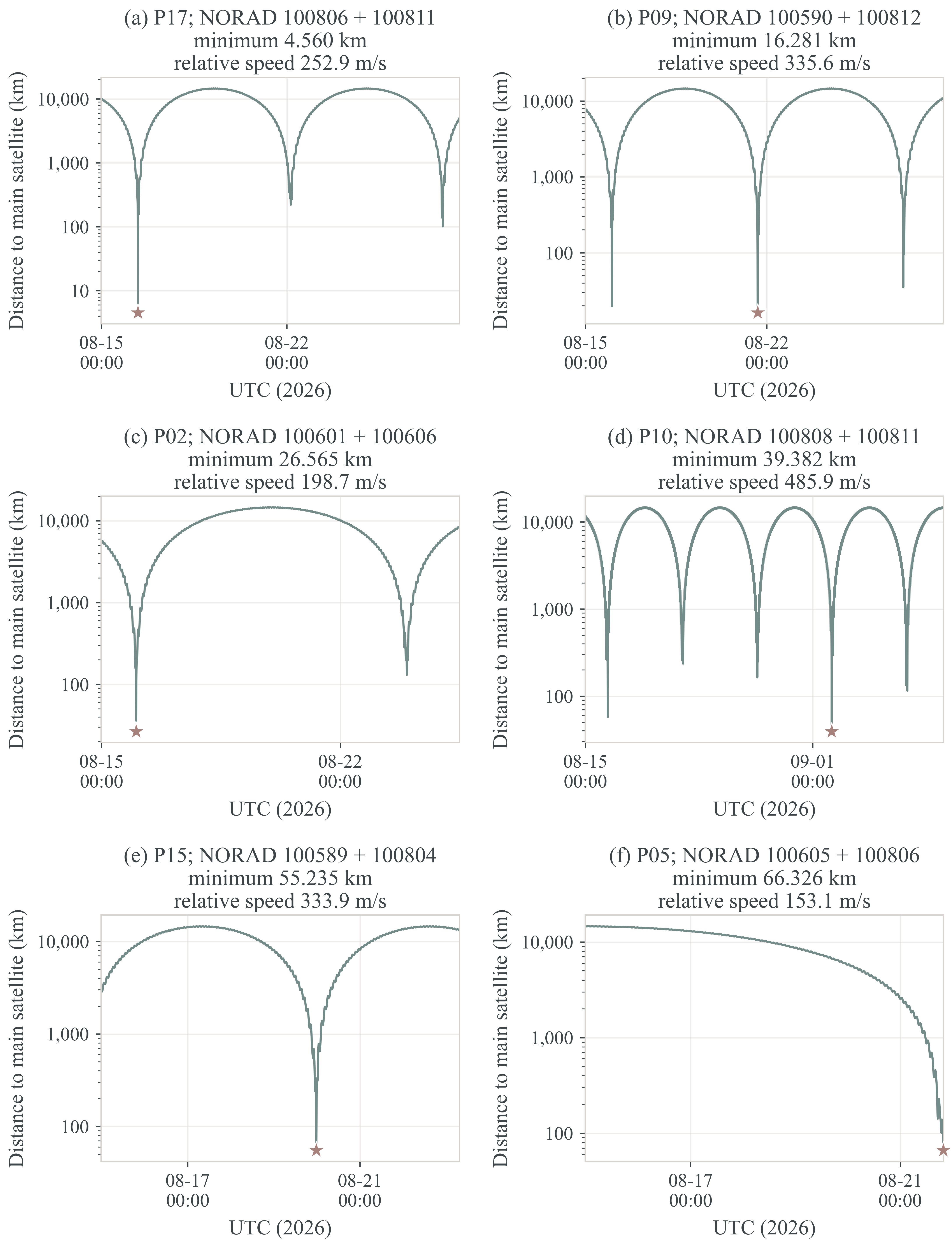}
  \caption{Back-propagation distance curves of representative parent bodies.}
  \label{fig:hidden_parent_tracebacks_best6}
\end{figure}

Each subplot represents a pair of child debris and its corresponding optimal minimum, with UTC on the horizontal axis and the parent body to primary-satellite distance on the vertical axis. The periodicity of these curves arises from the orbital phase and differential mean motion. Star markers denote the conditional extrema.

\subsection{Orbit Tracing Results}

This study ultimately screens all candidate breakup event points from both direct and secondary separations and selects those within 30 km of the primary satellite as the most probable events under the model assumptions adopted herein. Specifically, the screening metrics are the direct distance for single-debris candidates, the mean distance at a common UTC epoch for dual-debris direct separations, and the parent-body-to-primary-satellite distance for secondary separations. The candidates are first sorted in ascending order of distance. Overlapping candidates are then excluded if their cataloged members have already been selected, and the remaining events are numbered chronologically. This procedure yields six direct separation events and three secondary separation events, covering a total of 12 distinct cataloged debris. None of the dual-debris direct separations satisfies the 30 km criterion.

\begin{table}[h!]
\centering
\caption{Nine most probable candidate breakup event points}
\begin{tabular}{ccccc}
\toprule
\begin{tabular}[c]{@{}c@{}}Event \\ Source\end{tabular} & 
\begin{tabular}[c]{@{}c@{}}Hypothesized release UTC \\ 2026\end{tabular} & 
Cataloged debris & 
\begin{tabular}[c]{@{}c@{}}Distance to primary \\ satellite / km\end{tabular} & 
\begin{tabular}[c]{@{}c@{}}Relative velocity to \\ primary satellite / m/s\end{tabular} \\
\midrule
\begin{tabular}[c]{@{}c@{}}E01 \\ P02\end{tabular} & 08-16 00:19:45.590 & 100601 / 100606 & 26.565 & 198.701 \\
\begin{tabular}[c]{@{}c@{}}E02 \\ P17\end{tabular} & 08-16 08:58:22.574 & 100806 / 100811 & 4.560 & 252.917 \\
\begin{tabular}[c]{@{}c@{}}E03 \\ D0015\end{tabular} & 08-16 22:51:25.123 & 100578 & 12.601 & 669.134 \\
\begin{tabular}[c]{@{}c@{}}E04 \\ P09\end{tabular} & 08-21 15:29:06.671 & 100590 / 100812 & 16.281 & 335.576 \\
\begin{tabular}[c]{@{}c@{}}E05 \\ D0042\end{tabular} & 08-21 17:06:29.199 & 100605 & 24.797 & 76.548 \\
\begin{tabular}[c]{@{}c@{}}E06 \\ D0039\end{tabular} & 08-31 18:57:15.059 & 100602 & 24.724 & 396.108 \\
\begin{tabular}[c]{@{}c@{}}E07 \\ D0050\end{tabular} & 09-02 18:36:02.495 & 100809 & 20.615 & 418.906 \\
\begin{tabular}[c]{@{}c@{}}E08 \\ D0044\end{tabular} & 09-09 00:24:37.449 & 100803 & 18.264 & 149.239 \\
\begin{tabular}[c]{@{}c@{}}E09 \\ D0051\end{tabular} & 09-11 20:03:41.276 & 100810 & 29.752 & 724.141 \\
\bottomrule
\end{tabular}
\label{tab:most_probable_events}
\end{table}

Based on the aforementioned results for single-debris direct separation, the breakup of the YAOGAN 50 02 satellite likely comprises multiple distinct events; back-propagation fails to identify a common epoch at which the distances of all cataloged debris to the primary satellite simultaneously reach a minimum. Additionally, the secondary separation hypothesis yields plausible candidate events. Therefore, based on the attribution analysis, the breakup of YAOGAN 50 02 can be interpreted within the present modeling framework as a meteoroid or small debris impact that progressively damaged the surface coating, ultimately resulting in multiple non-catastrophic debris releases accompanied by secondary separation. It should be emphasized that, while this remains a plausible interpretation under the present assumptions, it has not yet been directly confirmed by observations.

\section{Debris Breakup and Evolution}
\label{manuscript-preparation}

\subsection{The Noncatastrophic Collision Breakup Model}
\label{language}

The nine most probable candidate breakup events derived from the orbit tracing calculation are assumed to have undergone non-catastrophic breakup. For each event, the debris cloud generation point is taken as the position of the candidate debris—or of the parent body immediately before secondary separation—at the candidate breakup epoch, rather than the position of the primary satellite. These events span 16 August–11 September.

\begin{figure}[h!t]
  \centering
  \includegraphics[width=.95\linewidth]{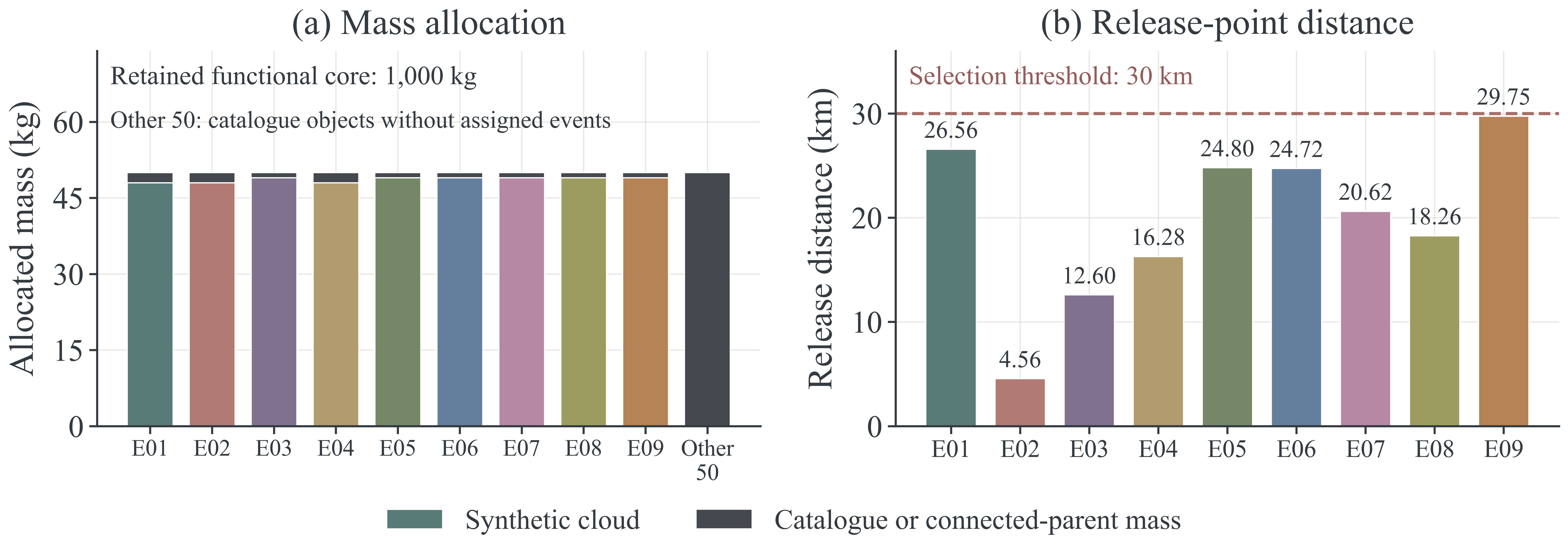}
  \caption{Times, masses, and historical release position deviations of the nine events.}
  \label{fig:event_mass_and_release_distances}
\end{figure}

The primary satellite has an initial mass of 1500 kg. A cumulative mass-loss fraction of one-third (i.e., 500 kg) is assumed, leaving a 1000 kg functional main body capable of normal operation. For each of P02 and P17, the two child debris are assumed to have masses of 1.5 kg and 0.5 kg, respectively. The child debris of P09 consist of two objects, each with a mass of 1 kg. The remaining cataloged debris each have a mass of 1 kg, and the 62 cataloged debris have a total mass of 62 kg.

\begin{table}[h!]
\centering
\caption{Debris cloud mass and quantity composition}
\begin{tabular}{lcll}
\toprule
Composition & \begin{tabular}[c]{@{}c@{}}Mass\\ kg\end{tabular} & Identity and quantity & Treatment \\
\midrule
Nine-event debris clouds & 438 & 10713 generated debris & \begin{tabular}[c]{@{}l@{}}3 debris clouds of 48 kg;\\ 6 debris clouds of 49 kg\end{tabular} \\
Nine-event cataloged debris & 12 & 12 NORAD objects & \begin{tabular}[c]{@{}l@{}}Direct separation of six debris;\\ secondary separation of two debris\\ from each of the three parent bodies\end{tabular} \\
\begin{tabular}[c]{@{}l@{}}Cataloged debris not assigned\\ to candidates\end{tabular} & 50 & 50 NORAD objects & \begin{tabular}[c]{@{}l@{}}Extrapolated according to their\\ respective reference initial states;\\ no new debris generated\end{tabular} \\
Overall total & 500 & 10775 debris & 10713 generated + 62 cataloged \\
Retained functional main body & 1000 & Primary satellite & \begin{tabular}[c]{@{}l@{}}Excluded from debris evolution\\ and flux calculations\end{tabular} \\
\bottomrule
\end{tabular}
\label{tab:debris_cloud_composition}
\end{table}

Three parent bodies undergo secondary separation. To maintain evolutionary continuity, each parent body is propagated from its candidate historical state to the separation epoch, and the two child debris objects are assumed to be co-located at the parent body's position. They retain their original relative velocities, such that their mass-weighted relative velocity sum is zero. This approach constitutes an instantaneous separation model, neglecting the rotation, geometric dimensions, and external torques of the connecting section.

\begin{table}[h!]
\centering
\caption{Secondary separation epochs and parent body parameters}
\begin{tabular}{ccccc}
\toprule
Event & 
\begin{tabular}[c]{@{}c@{}}Candidate parent \\ body\end{tabular} & 
\begin{tabular}[c]{@{}c@{}}Secondary separation UTC \\ 2026\end{tabular} & 
\begin{tabular}[c]{@{}c@{}}Child debris and \\ mass / kg\end{tabular} & 
\begin{tabular}[c]{@{}c@{}}Parent body \(A/m\) \\ m\(^2\)/kg\end{tabular} \\
\midrule
E01 / P02 & 08-16 00:19:45.590 & 08-25 11:52:41.875 & 100601 / 100606: 1.5 / 0.5 & 0.020 \\
E02 / P17 & 08-16 08:58:22.575 & 08-28 12:21:38.428 & 100806 / 100811: 1.5 / 0.5 & 0.200 \\
E04 / P09 & 08-21 15:29:06.672 & 08-28 19:53:34.395 & 100590 / 100812: 1.0 / 1.0 & 0.200 \\
\bottomrule
\end{tabular}
\label{tab:secondary_separation_parameters}
\end{table}

Debris breakup generation is modeled using the NASA non-catastrophic collision breakup model~\cite{JOHNSON20011377}, with modifications to the velocity increments applied to debris of different sizes~\cite{2020Debris}. The minimum debris size is \(L_{\min}=0.01\) m, and the material density is \(\rho_{\mathrm{mat}}=2,700\) kg/m\(^3\). The empirical coefficients are \(C_L=1.52\) and \(\beta=0.68\), respectively. The debris are assumed to be spherical aluminum particles.
\begin{align}
N_{\mathrm{c}} &= \left\lfloor C_{\mathrm{L}} \left( \frac{\rho_{\mathrm{mat}} L_{\min}^3}{M_{\mathrm{c}}} \right)^{-\beta} \right\rfloor \label{eq15} 
\end{align}
where \(N_{\mathrm{c}}\) is the number of debris generated per event, and \(\lfloor \cdot \rfloor\) denotes the floor function; \(C_{\mathrm{L}}=1.52\) and \(\beta=0.68\) are dimensionless empirical parameters; \(\rho_{\mathrm{mat}}\) is the material density scaling (kg/m\(^3\)); \(L_{\min}\) is the minimum debris size (m); and \(M_{\mathrm{c}}\) is the total mass of the composite cloud for the event (kg). Events with masses of 48 kg and 49 kg generate 1,179 and 1,196 debris, respectively.

\begin{align}
L_k &= \left( \frac{M_{\mathrm{c}}}{\rho_{\mathrm{mat}}} \left( \frac{k}{C_{\mathrm{L}}} \right)^{-\frac{1}{\beta}} \right)^{1/3}, \quad k = 1, \dots, N_{\mathrm{c}} \label{eq16} 
\end{align}
where \(k\) is the deterministic rank index in descending order of size, and this equation presents the ranked form of the empirical cumulative size law.

\begin{align}
m_k &= M_{\mathrm{c}} \frac{L_k^3}{\sum_{j=1}^{N_{\mathrm{c}}} L_j^3}, \quad \sum_{k=1}^{N_{\mathrm{c}}} m_k = M_{\mathrm{c}} \label{eq17} 
\end{align}
Here, \(m_k\) is the mass of the \(k\)-th composite object (kg), \(L_k\) and \(L_j\) are the corresponding ranked sizes (m), and \(j\) is the summation index. Allocating mass proportional to the cube of the size followed by global normalization ensures strict mass closure of the cloud. 

The area-to-mass ratio distribution is given as follows. To avoid taking logarithms of dimensional quantities directly, the reference length \(L_{\mathrm{ref}} = 1\) m and the reference area-to-mass ratio \(\sigma_{\mathrm{ref}} = 1\) m\(^2\)/kg are adopted.
\begin{align}
x_k = \log_{10} \left( \frac{L_k}{L_{\mathrm{ref}}} \right), \quad Y_k = \log_{10} \left( \frac{\left(\frac{A}{m}\right)_k^{\mathrm{raw}}}{\sigma_{\mathrm{ref}}} \right) \label{eq18}
\end{align}
where \(x_k\) is the dimensionless logarithmic size; \(Y_k\) is the dimensionless logarithmic area-to-mass ratio random variable before truncation; and \(\left(A/m\right)_k^{\mathrm{raw}}\) is the unclipped area-to-mass ratio of the \(k\)-th fragment (m\(^2\)/kg). \(Y_k\) is first sampled according to the empirical distribution given below and then subjected to endpoint truncation.

\begin{align}
\mu_{\mathrm{Y}}(x) &= 
\begin{cases}
-0.3, & x \le -1.75 \\
-0.3 - 1.4(x + 1.75), & -1.75 < x < -1.25
\end{cases}\label{eq19}
\end{align}
Here, \(\mu_{\mathrm{Y}}\) is the normal mean of the logarithmic area-to-mass ratio in the small- and medium-size regimes, with the cutoff values of \(-1.75\) and \(-1.25\) corresponding to approximately 0.0178 m and 0.0562 m, respectively. 

\begin{align}
\sigma_{\mathrm{Y}}(x) &= 
\begin{cases}
0.2, & x \le -1.75 \\
0.2 - 0.1333(x + 1.75), & -1.75 < x < -1.25
\end{cases}\label{eq20}
\end{align}
 \(\sigma_{\mathrm{Y}}\) is the dimensionless normal standard deviation of the logarithmic area-to-mass ratio in the small- and medium-size regimes.

\begin{align}
Y_k \mid x_k &\sim 
\begin{cases}
\mathrm{N}(\mu_{\mathrm{Y}}(x_k), \sigma_{\mathrm{Y}}^2(x_k)), & x_k < -1.25 \\
0.166 \mathrm{N}(-0.45, 0.55^2) + 0.834 \mathrm{N}(-0.90, 0.10^2), & x_k \ge -1.25
\end{cases}\label{eq21}
\end{align}
\(Y_k\) is the sampled logarithmic area-to-mass ratio for a given size \(x_k\). The values 0.166 and 0.834 for the large-size regime are the mixing probabilities of the two components; a component is first selected, and a sample is then drawn from its corresponding normal distribution, rather than summing two independent samples by weight.

\begin{align}
Y_k \mid x_k &\sim 
\begin{cases}
\mathrm{N}(\mu_{\mathrm{Y}}(x_k), \sigma_{\mathrm{Y}}^2(x_k)), & x_k < -1.25 \\
0.166 \mathrm{N}(-0.45, 0.55^2) + 0.834 \mathrm{N}(-0.90, 0.10^2), & x_k \ge -1.25
\end{cases}\label{eq21}
\end{align}
where \(\widetilde{Y}_k\) is the truncated dimensionless logarithmic area-to-mass ratio, and \(\left(A/m\right)_k\) is the final area-to-mass ratio used to model debris drag (m\(^2\)/kg), ranging from \(10^{-4}\) to \(10^2\) m\(^2\)/kg. This operation is endpoint clipping, in which out-of-bounds samples are clamped to the endpoints, rather than a truncated normal distribution that resamples out-of-bounds values. 

The velocity increments for debris of different sizes are given as follows.
\begin{align}
g_{\mathrm{v}}(q) &= \frac{0.0072q}{(1-q^2)^2} \exp\left( -\frac{8.69q}{1-q^2} \right), \quad 10^{-6} \le q \le 0.999\label{eq22}
\end{align}
where \(q\) is the dimensionless variable defined as the release velocity magnitude normalized by \(v_{\max}=150\) m/s, which serves as the velocity scale; and \(g_{\mathrm{v}}\) is the unnormalized probability density.

\begin{align}
F_{\mathrm{Q}}(q) &= \frac{\int_{10^{-6}}^{q} g_{\mathrm{v}}(s)\mathrm{d}s}{\int_{10^{-6}}^{0.999} g_{\mathrm{v}}(s)\mathrm{d}s}\label{eq23}
\end{align}
Here, \(F_{\mathrm{Q}}\) is the dimensionless normalized cumulative distribution function, and \(s\) is merely a dummy variable of integration in this equation. This function is constructed using 100,000 equally spaced points and trapezoidal integration, followed by normalization. 

\begin{align}
U_k &\sim \mathrm{U}(0,1), \quad Q_k = F_{\mathrm{Q}}^{-1}(U_k), \quad \Delta v_k = v_{\max} Q_k\label{eq24}
\end{align}
\(U_k\) is a uniformly distributed random number between 0 and 1, and \(Q_k\) is the normalized velocity sample for the \(k\)-th composite object; \(\Delta v_k\) is the non-negative release velocity magnitude (m/s).

\begin{align}
\xi_k &\sim \mathrm{U}(-1,1), \quad \psi_k \sim \mathrm{U}(0,2\pi)\label{eq25}
\end{align}
\(\xi_k\) is an independent uniform sample of the polar angle cosine, and \(\psi_k\) is an independent uniform sample of the azimuthal angle (rad); both are independent of the velocity magnitude samples. Uniformly sampling the cosine rather than the polar angle itself ensures isotropy of the spherical direction. 

\begin{align}
\widehat{\boldsymbol{d}}_k &= \begin{bmatrix} (1-\xi_k^2)^{1/2} \cos\psi_k \\ (1-\xi_k^2)^{1/2} \sin\psi_k \\ \xi_k \end{bmatrix}, \quad \Delta \boldsymbol{v}_k = \Delta v_k \widehat{\boldsymbol{d}}_k \label{eq26}
\end{align}
\(\widehat{\boldsymbol{d}}_k\) is the dimensionless unit vector of the release direction; \(\Delta \boldsymbol{v}_k\) is the release velocity increment vector, with \(\Delta v_k\) as its magnitude. The directions are expressed in the inertial axis system of the candidate root state, without any sputtering cone angle constraints. The random seed is 50,212,026, and the seeds for individual events are derived at intervals of 1,009; a total of 10,713 generated debris are produced across the nine debris clouds.

\begin{figure}[h!t]
  \centering
  \includegraphics[width=.95\linewidth]{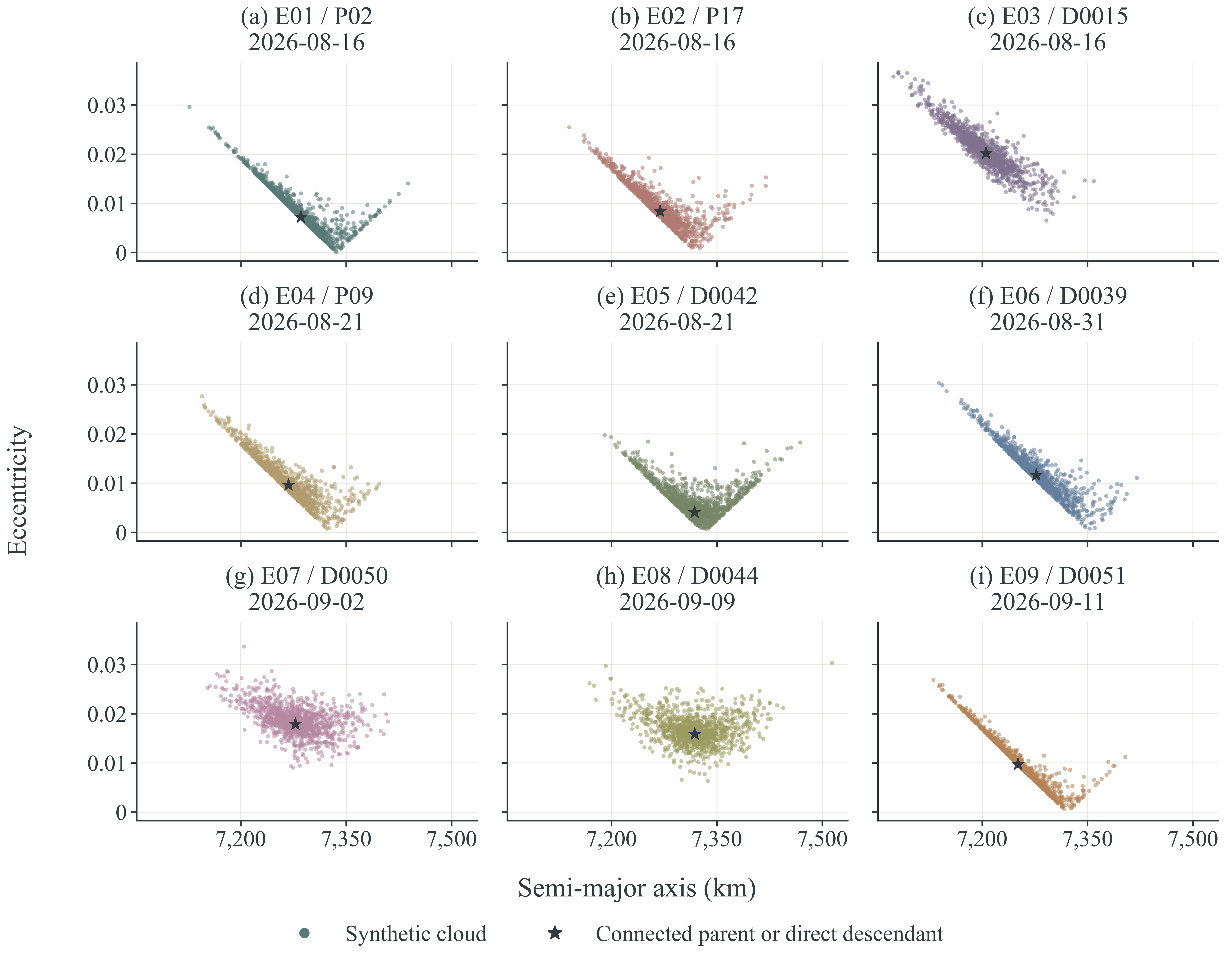}
  \caption{Semi-major axis and eccentricity distributions of debris for the nine events at their respective release epochs.}
  \label{fig:semimajor_eccentricity_distribution}
\end{figure}

Each subplot presents a single event. The point clouds display the initial osculating semi-major axis a and eccentricity e distributions of the generated debris, with cataloged debris and parent bodies highlighted. Velocity perturbations in different directions simultaneously alter both the orbital energy and the eccentricity vector, producing slanted bands, kinks, or fan-shaped structures. These morphological features originate from the prescribed root states and isotropic velocity sampling. Note that each subplot corresponds to a distinct epoch.

\subsection{Debris Cloud Evolution}
\label{length-of-manuscripts}

The nine events are propagated from their respective historical release epochs, and the three parent-body chains are replaced by their two child debris objects at the designated epochs. Meanwhile, the 50 unassigned cataloged debris are propagated from their respective reference states. These trajectories are then propagated together to a common reference epoch, 2026-09-23 00:00:00. Starting from this epoch, the debris are further propagated for 1, 3, 5, 7, 30, and 60 days. During propagation, debris reaching altitudes below 120 km are assumed to undergo atmospheric reentry and ablation, and are thus excluded from subsequent computations. The propagation employs the same perturbation force model as the source-tracing process. The formulations for the semi-major axis and eccentricity are given as follows.

\begin{align}
a &= \left( \frac{2}{r} - \frac{v^2}{\mu_{\mathrm{E}}} \right)^{-1}, \quad e = \left\| \frac{\boldsymbol{v} \times (\boldsymbol{r} \times \boldsymbol{v})}{\mu_{\mathrm{E}}} - \frac{\boldsymbol{r}}{r} \right\| \label{eq28}
\end{align}
where \(a\) is the instantaneous osculating semi-major axis (km), and \(e\) is the dimensionless orbital eccentricity. \(\boldsymbol{h}\) is the specific angular momentum, defined as the cross product of the position and velocity vectors (km\(^2\)/s). The first-order mean precession rates of the right ascension of the ascending node (RAAN) and the argument of perigee are given by: 
\begin{align}
\dot{\Omega} &= -\frac{3}{2} J_2 n \left( \frac{R_{\mathrm{E}}}{p} \right)^2 \cos i \label{eq29}
\end{align}
where \(\Omega\) is the RAAN, and \(i\) is the orbital inclination.
\begin{align}
\dot{\omega} &= \frac{3}{4} J_2 n \left( \frac{R_{\mathrm{E}}}{p} \right)^2 \left( 5 \cos^2 i - 1 \right) \label{eq30}
\end{align}
where \(\omega\) is the argument of perigee. For a retrograde orbit of approximately \(142^\circ\), \(\cos i\) is negative, resulting in a positive first-order \(J_2\) RAAN precession rate; differences in semi-major axis, eccentricity, and inclination further induce differential precession. Energy dissipation caused by atmospheric drag alters \(a\) and the precession rates, causing each debris cloud to both spread along-track and gradually diverge in its angular elements. The evolution distributions of the semi-major axis, RAAN, and argument of perigee for the debris clouds are shown in the following figures.

\begin{figure}[h!t]
  \centering
  \includegraphics[width=.95\linewidth]{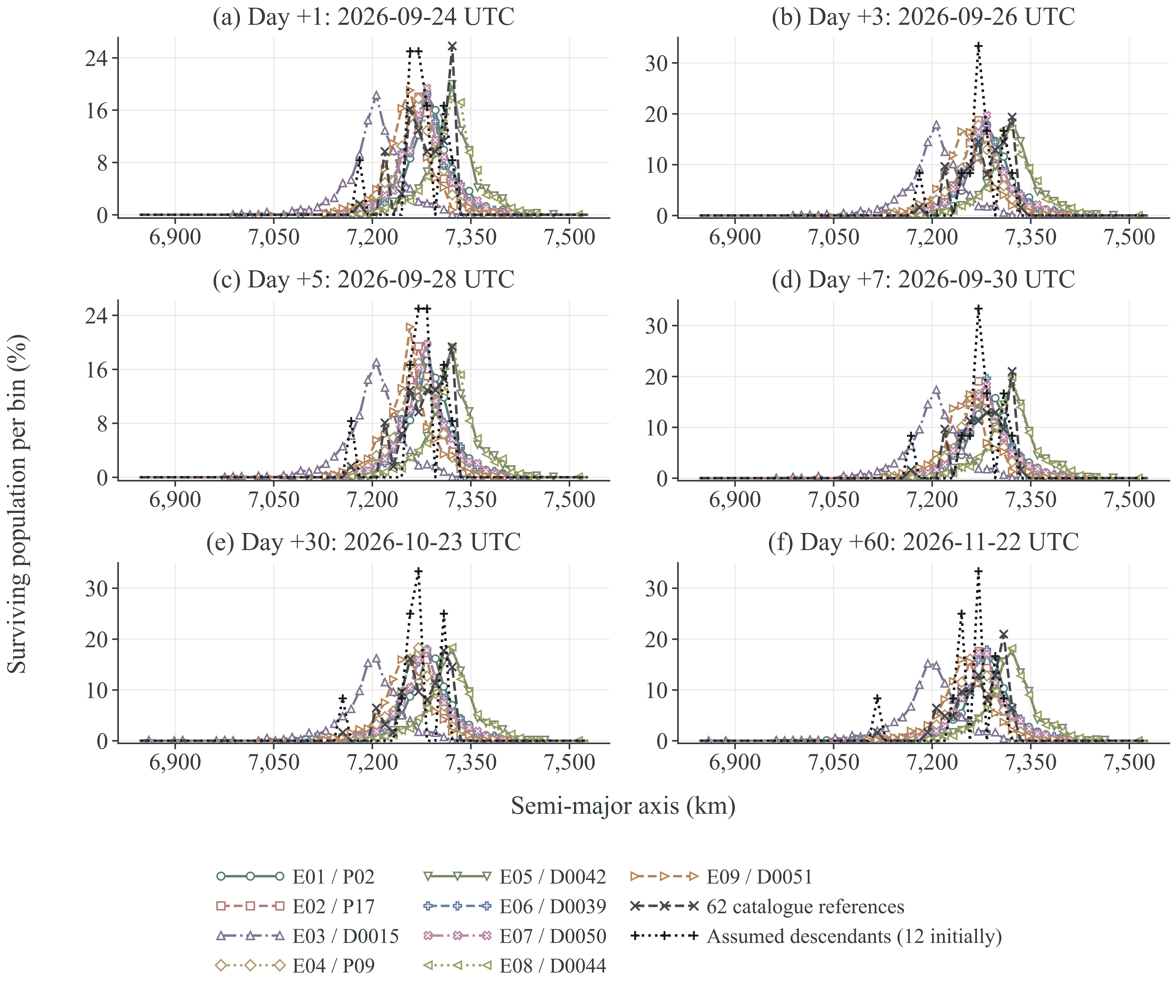}
  \caption{Semi-major axis distributions at 1, 3, 5, 7, 30, and 60 days.}
  \label{fig:evolution_semi_major_axis}
\end{figure}.

As Fig.~\ref{fig:evolution_semi_major_axis}, the six subplots show the semi-major axis distributions of the debris clouds at 1, 3, 5, 7, 30, and 60 days, with each colored curve representing the debris distribution of a single event. The peak positions and the lower semi-major axis tail reflect both the initial orbital energy distribution of the debris and the differences in their subsequent orbital decay. Under otherwise similar conditions, a higher area-to-mass ratio generally leads to greater drag acceleration and thus faster semi-major axis decay.

\begin{figure}[h!t]
  \centering
  \includegraphics[width=.95\linewidth]{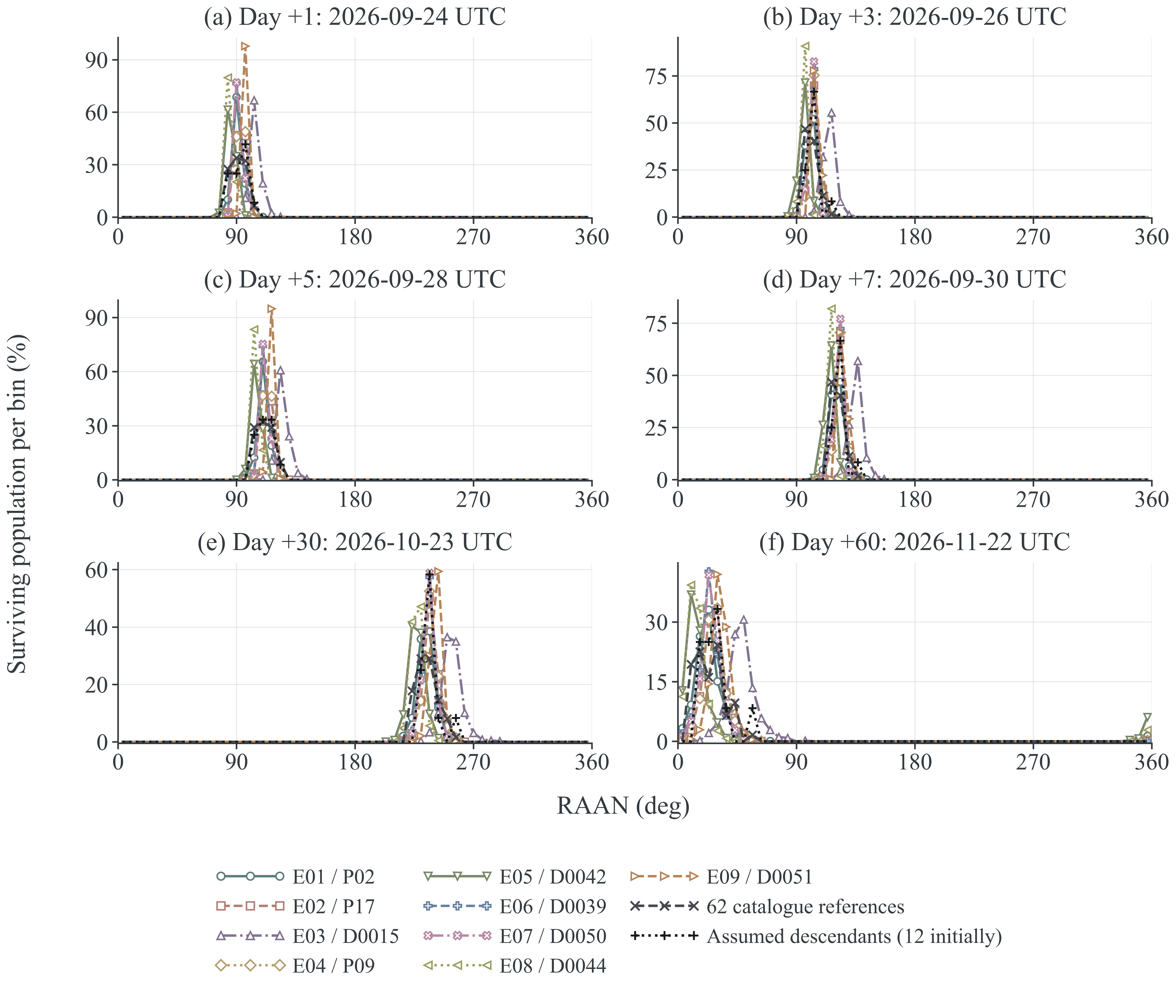}
  \caption{RAAN distributions at 1, 3, 5, 7, 30, and 60 days.}
  \label{fig:evolution_raan}
\end{figure}

As Fig.~\ref{fig:evolution_raan},debris with initially similar orbital planes progressively diverge due to differential \(J_2\) precession rates. The peak shifts and width variations of the debris clouds reflect the differential evolution of their orbital plane orientations.

\begin{figure}[h!t]
  \centering
  \includegraphics[width=.95\linewidth]{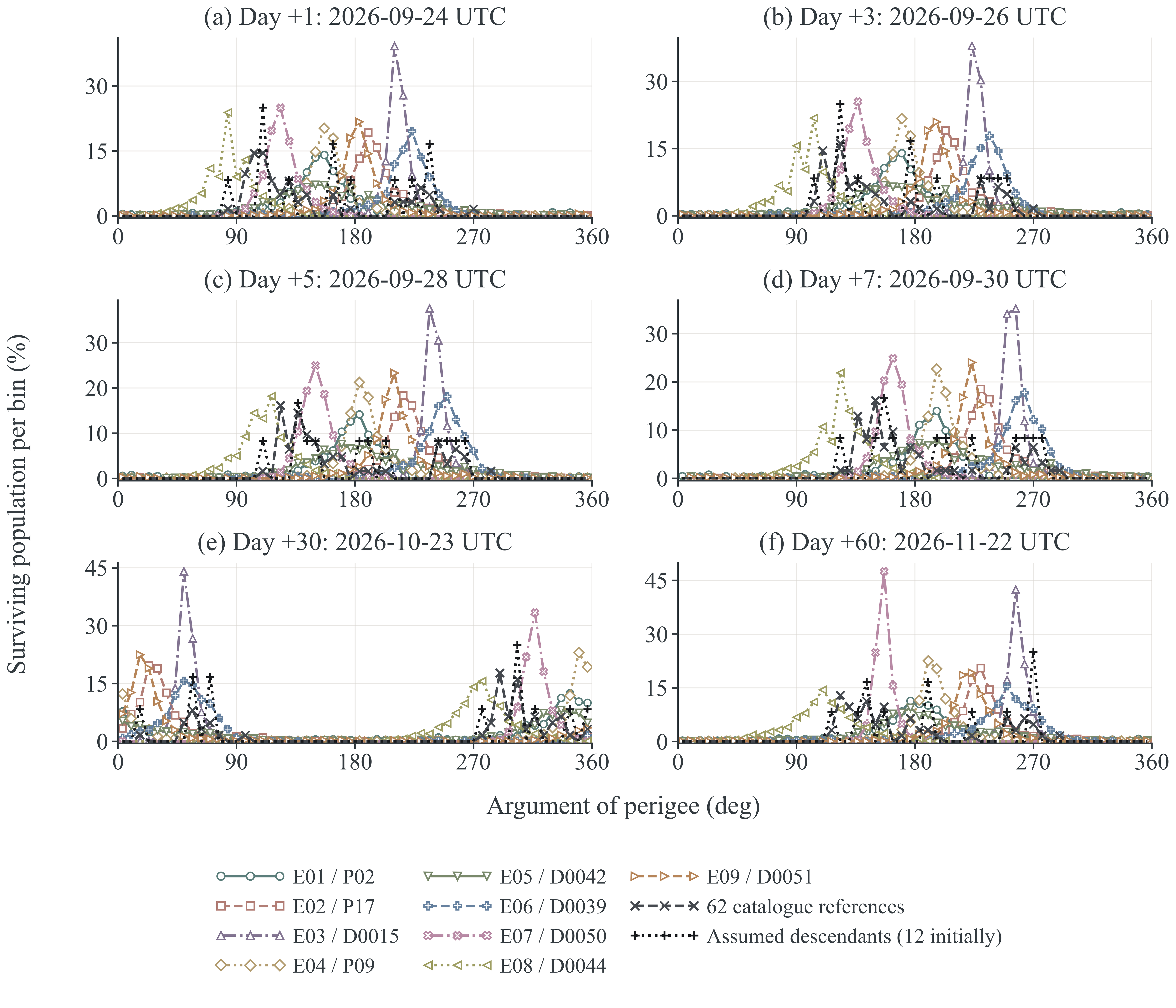}
  \caption{Argument of perigee distributions at 1, 3, 5, 7, 30, and 60 days.}
  \label{fig:evolution_argp}
\end{figure}

The broad, and sometimes multi-peaked, angular distributions shown in the Fig.~\ref{fig:evolution_argp} are jointly governed by \(J_2\) perigee precession, the initial eccentricity vector, and short-period perturbations. For near-circular orbits, the direction of perigee is inherently unstable; when the eccentricity is very small, even a slight variation in the eccentricity vector can cause a large change in the argument of perigee. The evolution of the debris clouds generated by the nine events at 1, 3, 5, 7, 30, and 60 days is presented as follows.

\begin{figure}[h!t]
  \centering
  \includegraphics[width=.95\linewidth]{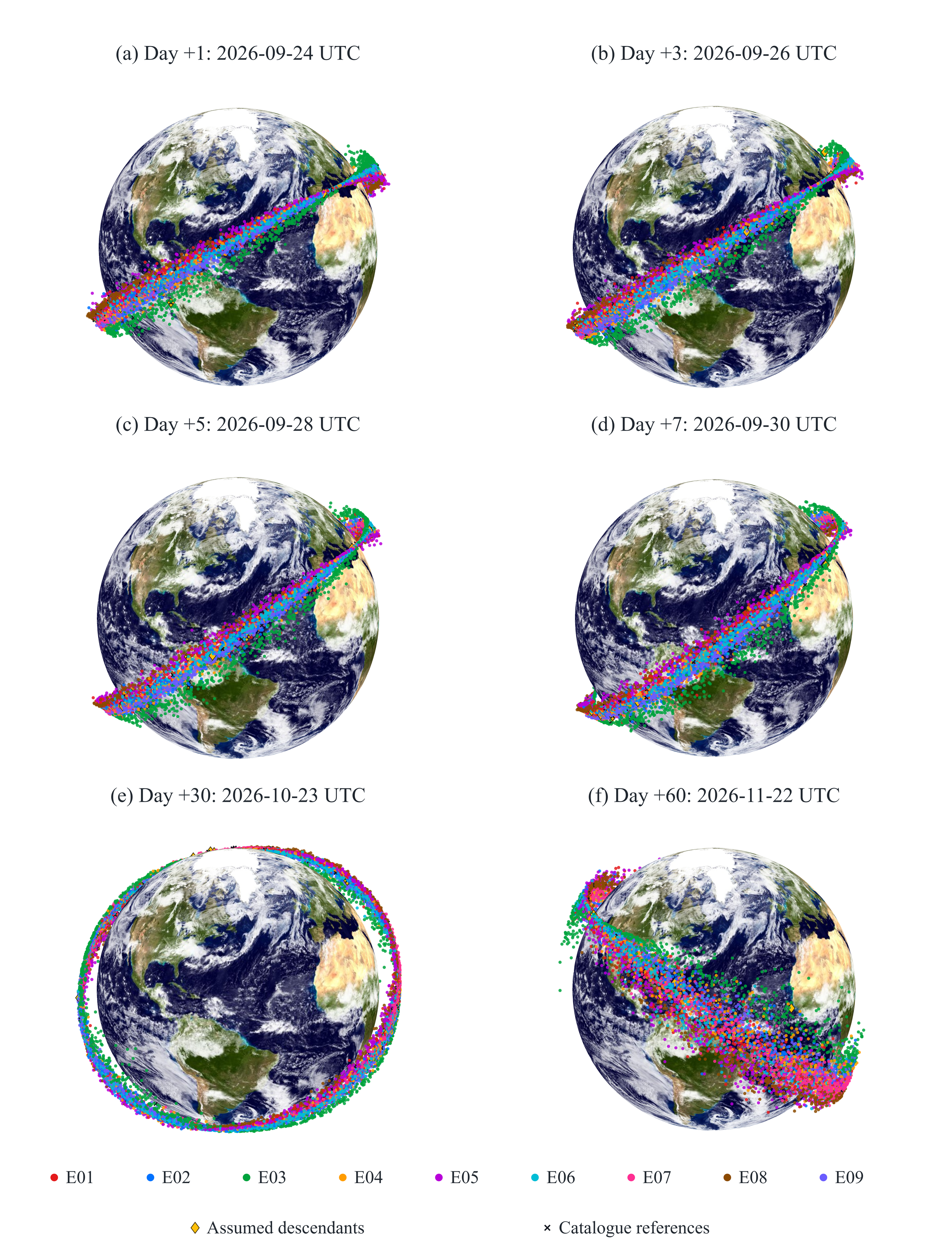}
  \caption{Spatial distribution of the debris cloud on six dates.}
  \label{fig:matlab_evolution_globe}
\end{figure}

As Fig.~\ref{fig:matlab_evolution_globe}, the six panels illustrate the evolution of the debris cloud at 1, 3, 5, 7, 30, and 60 days post-event. Different colors denote debris generated by distinct breakup events. The debris clouds progressively disperse along the orbit and coalesce, forming elongated, time-dependent bands. The debris exhibits primarily along-track dispersion rather than isotropic expansion from the breakup point. Furthermore, debris from the various events becomes highly spatially intermixed, and the overall distribution displays pronounced anisotropy and non-uniformity. Initially, the clouds remain confined to the immediate vicinity of their respective breakup orbits. Over time, these debris bands broaden and extensively overlap, indicating a growing cross-track dispersion component.

\section{Debris Cloud Flux Assessment}
\label{detailed-formatting-instructions}

\subsection{Target Spacecraft}
\label{headingsection-levels-numbered}

Target A (SEDSAT 1, NORAD 25509) is in a prograde orbit with a small plane angle relative to the debris-cloud orbital plane, making it nearly coplanar with the cloud. Target B (NOAA 20, NORAD 43013) is in a near-polar orbit and crosses the debris cloud plane at a large angle. Target A, with an inclination of approximately \(31^\circ\), moves opposite to the retrograde debris cloud (inclination \(\approx 142^\circ\)), yielding a relative velocity approaching twice the orbital velocity. Target B has an inclination of approximately \(98.7^\circ\) and is retrograde. On 23 September, the unsigned plane angles between the debris cloud and the orbits of Targets A and B are \(8.346^\circ\) and \(81.250^\circ\), respectively.

For dates within the valid cached history available from public data, the target spacecraft are propagated using SGP4 states derived from the selected TLEs. Beyond the last valid cached orbital epoch, because both targets are operational satellites, their orbital elements \(a\), \(e\), \(i\), \(\Omega\), and \(\omega\) are held constant, and the mean anomaly is propagated using the two-body mean motion. Historical SGP4 states are used on days 1, 3, 5, 7, and 30; fixed orbital elements are adopted on day 60.

The flux coordinate transformation uses the direct celestial TEME-to-GCRS rotation, incorporating IAU 2006 precession--nutation and the GMST82--ERA difference angle; the velocity transformation retains the rotation-derivative term. Replacing UT1 with UTC in the difference-angle calculation introduces only a small approximation.


\subsection{Calculation of Flux, Momentum-weighted encounter intensity, and Kinetic-energy-weighted encounter intensity}
\label{footnotes}

Conventional flux calculations can only assess whether a target spacecraft will collide with a debris cloud; they cannot assess the severity of such a collision. Therefore, building on the flux concept, this study introduces Momentum-weighted encounter intensity and Kinetic-energy-weighted encounter intensity to quantify collision severity.

Because the numerically computed evolution results are discrete, whereas flux calculations require continuous values, Gaussian kernel density estimation is employed. For the target position \(\mathbf{r}_T\) and the debris position \(\mathbf{r}_i\), the distance is defined as \(d_i=\|\mathbf{r}_T-\mathbf{r}_i\|\). A three-dimensional isotropic Gaussian kernel with bandwidth \(h_K=600\ \mathrm{km}\) is used and truncated at \(R_K=1{,}800\ \mathrm{km}\). Hereinafter, lengths in the kernel are expressed in meters so that the density has units of \(\mathrm{m}^{-3}\).

\begin{align}
K_h(d) &= \frac{\exp\left( -\frac{d^2}{2h_{\mathrm{K}}^2} \right)}{(2\pi)^{3/2} h_{\mathrm{K}}^3} \mathbb{1}(d \le 3h_{\mathrm{K}}) \label{eq31}
\end{align}
Here, \(K_h\) is the truncated three-dimensional isotropic Gaussian kernel (in \(\mathrm{m}^{-3}\)); \(d\) is the spatial distance between the target and a debris fragment (in \(\mathrm{m}\)); \(h_K\) is the kernel bandwidth; and \(\mathbb{1}\) is the indicator function, which takes the value of 1 if the condition in parentheses is satisfied and 0 otherwise. The search radius \(R_K\) is equal to three times the bandwidth.
\begin{align}
v_{\mathrm{N}}(\boldsymbol{r}_{\mathrm{T}}) &= \sum_i K_h(d_i) \,, \quad u_i = \|\boldsymbol{v}_i - \boldsymbol{v}_{\mathrm{T}}\| \label{eq32}
\end{align}
where\(\nu_{\mathrm{N}}\) is the kernel-smoothed number density at the target position (in \(\mathrm{m}^{-3}\)); the summation is performed over all surviving objects with unique identities and unit weights within the unified population. \(u_i\) is the magnitude of the relative velocity of the debris with respect to the target (in \(\mathrm{m/s}\)); \(\boldsymbol{v}_i\) and \(\boldsymbol{v}_{\mathrm{T}}\) are the velocities of the debris and the target, respectively, in the same inertial frame. The reference object herein is the target spacecraft.

Here, \(h_K\) is the smoothing scale used to convert discrete objects into a spatial density, while \(R_K\) denotes the search neighborhood rather than the physical collision radius. The single-object weights at distances of 600, 1200, and 1800 km from the center are approximately 0.607, 0.135, and 0.0111, respectively, and are set to zero beyond 1800 km. Within a three-dimensional sphere, three bandwidths do not enclose the 99.73\% characteristic of a one-dimensional normal distribution; instead, they enclose approximately 97.07\% of the integrated mass of the untruncated three-dimensional kernel. Because the truncated kernel is not renormalized in this study, approximately 2.93\% of the mass outside this boundary is discarded. The number  fluxe is derived using the instantaneous relative velocity magnitude \(u_i\) and mass \(m_i\). For reporting, the number flux is annualized by multiplying by the number of seconds in one year (31,557,600 s), while the other two fluxes remain in SI units.
\begin{align}
F_{\mathrm{N}} &= \sum_i K_h(d_i)u_i \label{eq33}
\end{align}
Here, \(F_{\mathrm{N}}\) is the number flux (in \(\mathrm{m}^{-2}\cdot\mathrm{s}^{-1}\)), \(u_i\) is the magnitude of the relative velocity with respect to the target (in \(\mathrm{m/s}\)), and the summation includes all valid surviving objects. The annualized number flux is obtained by multiplying this equation by \(31,557,600\ \mathrm{s/yr}\), with units of \(\mathrm{m}^{-2}\cdot\mathrm{yr}^{-1}\).
\begin{align}
\boldsymbol{u}_i &= \boldsymbol{v}_i - \boldsymbol{v}_{\mathrm{T}}, \quad & \boldsymbol{p}_i &= m_i \boldsymbol{u}_i \label{eq34}
\end{align}
\begin{align}
\mathcal{H}_{i,\mathrm{kin}} &= \frac{\boldsymbol{p}_i^{\mathrm{T}} \boldsymbol{p}_i}{2m_i} = \frac{m_i u_i^2}{2}\label{eq35}
\end{align}
where \(\boldsymbol{u}_i\) is the instantaneous velocity vector of the \(i\)-th debris relative to the target (\(\mathrm{m/s}\)); \(\boldsymbol{v}_i\) and \(\boldsymbol{v}_{\mathrm{T}}\) are the velocities of the debris and the target in the same inertial coordinate frame, respectively; \(\boldsymbol{p}_i\) is the corresponding relative translational momentum (\(\mathrm{kg \cdot m/s}\)); \(m_i\) is the mass of the debris (\(\mathrm{kg}\)); and \(u_i\) is the magnitude of the relative velocity vector (\(\mathrm{m/s}\)). \(\mathcal{H}_{i,\mathrm{kin}}\) is the Hamiltonian kinetic energy term expressed in terms of relative momentum (\(\mathrm{J}\)). Notably, only the relative translational kinetic energy is adopted here; this term excludes the gravitational potential energy and is not regarded as the total Hamiltonian of the entire orbital system.
\begin{align}
I_{\mathrm{M}} &= 2 \sum_i K_h(d_i)\mathcal{H}_{i,\mathrm{kin}}\label{eq36}
\end{align}
\begin{align}
I_{\mathrm{K}} &= \sum_i K_h(d_i)\mathcal{H}_{i,\mathrm{kin}}\sqrt{\frac{2\mathcal{H}_{i,\mathrm{kin}}}{m_i}}\label{eq37}
\end{align}
where \(I_{\mathrm{M}}\) is the momentum-weighted encounter intensity (\(\mathrm{N/m^2}\)) and \(I_{\mathrm{K}}\) is the kinetic-energy-weighted encounter intensity (\(\mathrm{W/m^2}\)). The square root term yields the relative speed (\(\mathrm{m/s}\)). The summation is performed over all unique and surviving objects within the unified population, with each object assigned a counting weight of 1. In the expression for the kinetic-energy-weighted encounter intensity, the first factor characterizes the spatial concentration of relative kinetic energy within the target's neighborhood, while the second factor further incorporates the encounter speed.

At each output date, the positions and velocities of all debris objects are first frozen. The target is then propagated over one orbital revolution starting from that date, with its state sampled at 2880 equally spaced time intervals. The horizontal-axis phase, defined as \(\varphi_j = 360^\circ j/N_\varphi\), denotes the sampling time progression. Although the target state evolves along the orbit, all samples utilize the same frozen debris snapshot; thus, the debris and target are not propagated synchronously over the orbital revolution.
\begin{align}
\bar{\mathcal{J}}_q &= \frac{1}{N_\varphi} \sum_{j=0}^{N_\varphi-1} \mathcal{J}_q(\varphi_j), \quad & \mathcal{J}_{q,\mathrm{peak}} &= \max_j \mathcal{J}_q(\varphi_j)  \label{eq38}
\end{align}
where \(\mathcal{J}_q\) denotes a unified index notation, with the subscript \(q \in \{\mathrm{N, M, K}\}\) taking upright labels; specifically, \(\mathcal{J}_{\mathrm{N}}\), \(\mathcal{J}_{\mathrm{M}}\), and \(\mathcal{J}_{\mathrm{K}}\) are defined as \(F_{\mathrm{N}}\), \(I_{\mathrm{M}}\), and \(I_{\mathrm{K}}\), respectively. \(\bar{\mathcal{J}}_q\) is the orbital sampling average including zero-support points, and \(\mathcal{J}_{q,\mathrm{peak}}\) is the discrete sampling peak. \(N_\varphi = 2,880\) is the number of equally spaced time samples per orbit, with \(j\) ranging from \(0\) to \(2,879\); \(\varphi_j\), defined as \(360^\circ \times j / N_\varphi\), represents the sampling progress.

The orbit average includes all zero-support samples. The peak value corresponds to the maximum discrete sample, and the peak positions of the three metrics may differ. Spatial neighborhoods are queried using a cKDTree, with contributions from cataloged, synthetic, and event-grouped sources accumulated synchronously, and their sum is verified to equal the total value.

\begin{table}[h!]
\centering
\caption{Orbit-Averaged and Peak Fluxes of Target A}
\label{tab:target_a_flux}
\begin{tabular}{c c c c c}
\toprule
\multirow{2}{*}{Days} & \makecell{Number Flux Mean/Peak \\ (\(\mathrm{m}^{-2} \cdot \mathrm{yr}^{-1}\))} & \makecell{Momentum-weighted encounter  \\ intensity/Peak(\(\mathrm{N/m}^2\))} & \makecell{Kinetic-energy-weighted  \\ encounter intensity/Peak(\(\mathrm{W/m}^2\))} & \makecell{Non-zero Samples \\ (/2880)} \\
\midrule
1 & \makecell{2.686202e-05 \\ 3.941859e-05} & \makecell{6.054387e-10 \\ 1.981876e-09} & \makecell{4.489892e-06 \\ 1.463990e-05} & \makecell{2880} \\
\midrule
3 & \makecell{1.293331e-05 \\ 4.485333e-05} & \makecell{3.734439e-10 \\ 1.922365e-09} & \makecell{2.743675e-06 \\ 1.398192e-05} & \makecell{2880} \\
\midrule
5 & \makecell{6.669686e-06 \\ 3.995781e-05} & \makecell{7.866486e-11 \\ 5.672539e-10} & \makecell{5.700819e-07 \\ 4.051454e-06} & \makecell{1606} \\
\midrule
7 & \makecell{4.773756e-06 \\ 3.870138e-05} & \makecell{5.560668e-11 \\ 5.065255e-10} & \makecell{3.928172e-07 \\ 3.628346e-06} & \makecell{1203} \\
\midrule
30 & \makecell{6.673651e-06 \\ 4.123049e-05} & \makecell{1.540355e-10 \\ 1.275299e-09} & \makecell{1.107878e-06 \\ 9.168518e-06} & \makecell{2875} \\
\midrule
60 & \makecell{3.091054e-06 \\ 2.571865e-05} & \makecell{3.765535e-11 \\ 3.947735e-10} & \makecell{2.467627e-07 \\ 2.610055e-06} & \makecell{1507} \\
\bottomrule
\end{tabular}
\end{table}

\begin{table}[h!]
\centering
\caption{Orbit-Averaged and Peak Fluxes of Target B}
\label{tab:target_b_flux}
\begin{tabular}{c c c c c}
\toprule
\multirow{2}{*}{Days} & \makecell{Number Flux Mean/Peak \\ (\(\mathrm{m}^{-2} \cdot \mathrm{yr}^{-1}\))} & \makecell{Momentum-weighted encounter \\ intensity/Peak(\(\mathrm{N/m}^2\))} & \makecell{Kinetic-energy-weighted  \\ encounter intensity/Peak(\(\mathrm{W/m}^2\))} & \makecell{Non-zero Samples \\ (/2880)} \\
\midrule
1 & \makecell{2.469741e-06 \\ 3.749786e-05} & \makecell{2.190423e-11 \\ 3.791081e-10} & \makecell{1.217045e-07 \\ 2.111399e-06} & \makecell{578} \\
\midrule
3 & \makecell{2.273997e-06 \\ 3.449691e-05} & \makecell{2.280579e-11 \\ 4.586015e-10} & \makecell{1.199419e-07 \\ 2.400532e-06} & \makecell{535} \\
\midrule
5 & \makecell{2.170974e-06 \\ 3.379040e-05} & \makecell{5.518983e-11 \\ 1.189042e-09} & \makecell{2.855842e-07 \\ 6.139763e-06} & \makecell{511} \\
\midrule
7 & \makecell{2.072031e-06 \\ 3.174869e-05} & \makecell{1.423958e-11 \\ 2.165723e-10} & \makecell{6.982458e-08 \\ 1.063881e-06} & \makecell{509} \\
\midrule
30 & \makecell{1.696344e-06 \\ 1.246032e-05} & \makecell{8.489545e-12 \\ 7.827813e-11} & \makecell{2.353077e-08 \\ 2.150374e-07} & \makecell{1346} \\
\midrule
60 & \makecell{2.824611e-06 \\ 2.505227e-05} & \makecell{4.485120e-11 \\ 3.627676e-10} & \makecell{2.796917e-07 \\ 2.267505e-06} & \makecell{1223} \\
\bottomrule
\end{tabular}
\end{table}

On Day 1, the orbit-averaged annualized number flux of Target A is approximately 10.88 times that of Target B, while its peak flux is only about 1.05 times higher. All 2880 samples for Target A fall within the kernel support region, whereas Target B exhibits only 578 samples. This indicates that although Target B can locally achieve a number flux peak comparable to that of Target A, it remains distant from the debris environment during most orbital phases. For Target A, the density-weighted average relative velocity in the non-zero region is approximately 14.838 km/s, and the relative velocity at the number flux peak is approximately 15.044 km/s; the corresponding values for Target B are approximately 11.035 and 11.802 km/s. These findings reflect the high-speed encounters arising from near-coplanar retrograde motion.

Within each physical quantity, a log-normalized color scale is shared across both targets and the six dates, although the three quantities employ different units and colormaps. Gray orbital segments represent regions devoid of objects within the truncated kernel. The projection axes denote the Geocentric Inertial (GCI) right ascension and declination, and the orbits shown represent the motion trajectories of the target spacecraft.

\begin{figure}[h!t]
  \centering
  \includegraphics[width=.95\linewidth]{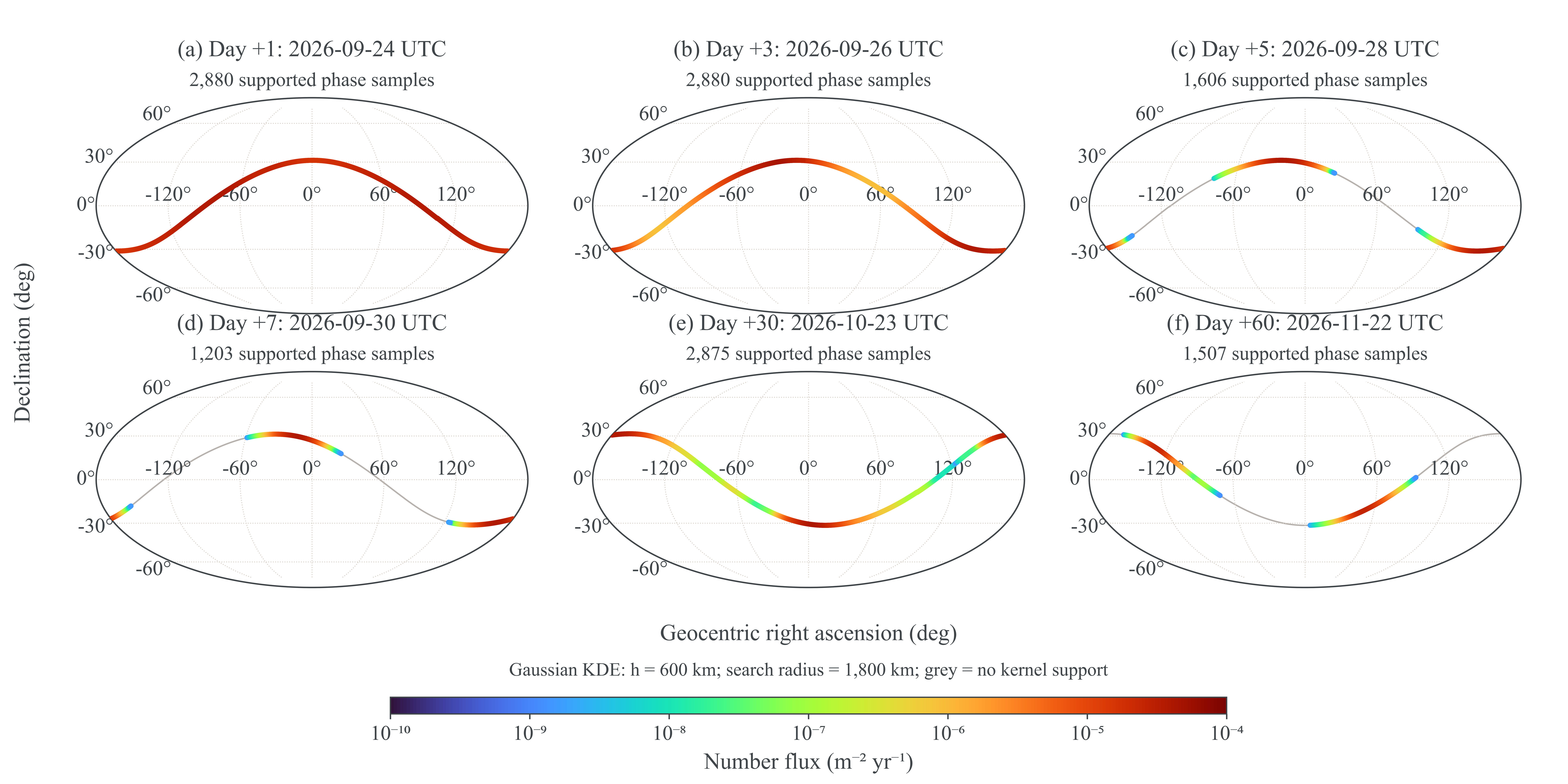}
  \caption{Inertial orbital projections of the number flux for Target A on six dates.}
  \label{fig:target_a_numberflux_mollweide}
\end{figure}

As Fig.~\ref{fig:target_a_numberflux_mollweide}, the support arc coverage for Target A exhibits notable variation across the dates because Target A is an operational satellite, whereas the debris cloud continuously precesses under perturbation forces. Peak position shifts arise from the combined effects of the debris cloud's phase and precession. 

\begin{figure}[h!t]
  \centering
  \includegraphics[width=.95\linewidth]{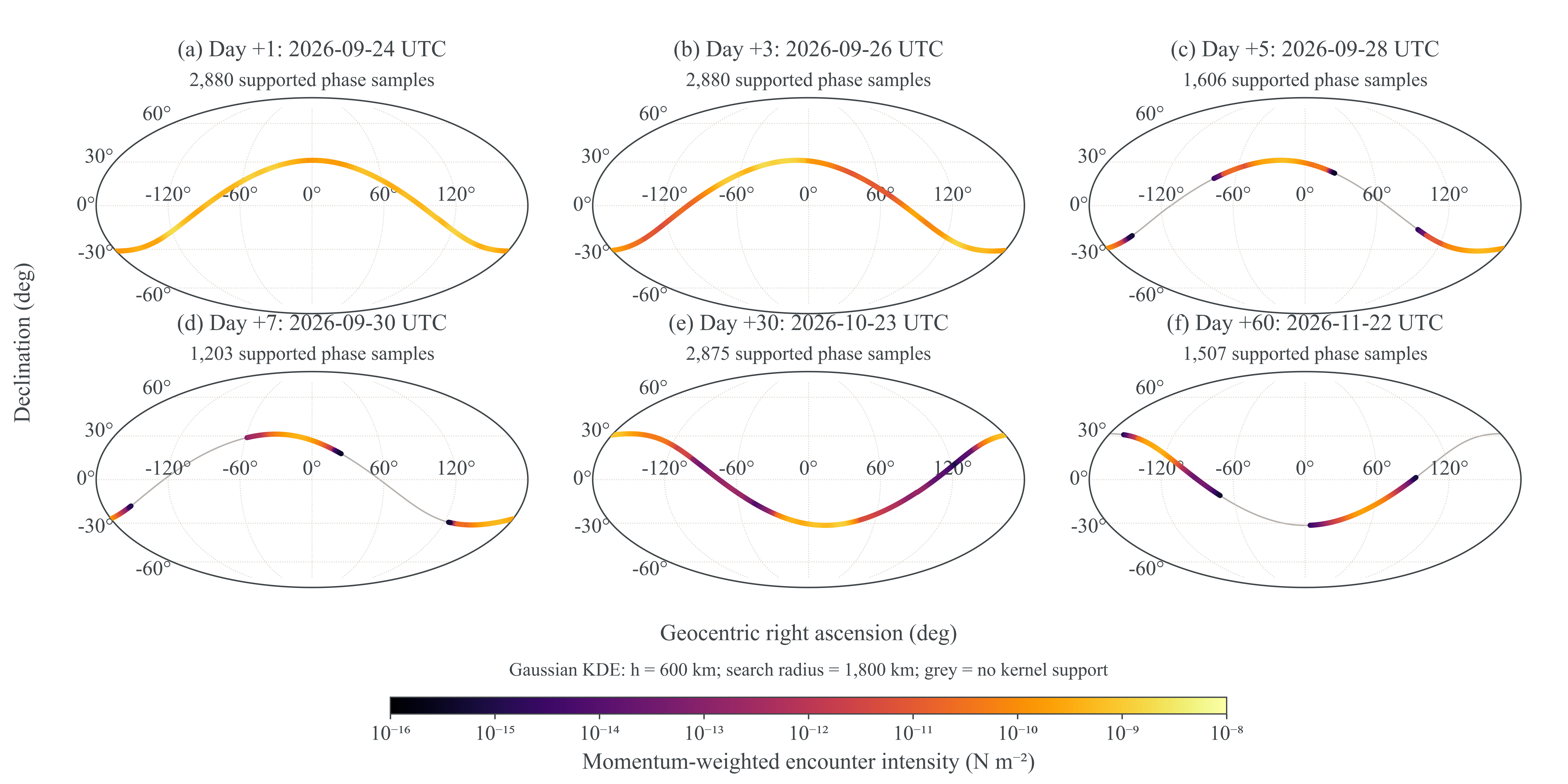}
  \caption{Inertial orbital projections of the momentum-weighted encounter intensity for Target A on six dates.}
  \label{fig:target_a_momentum_mollweide}
\end{figure}

\begin{figure}[h!t]
  \centering
  \includegraphics[width=.95\linewidth]{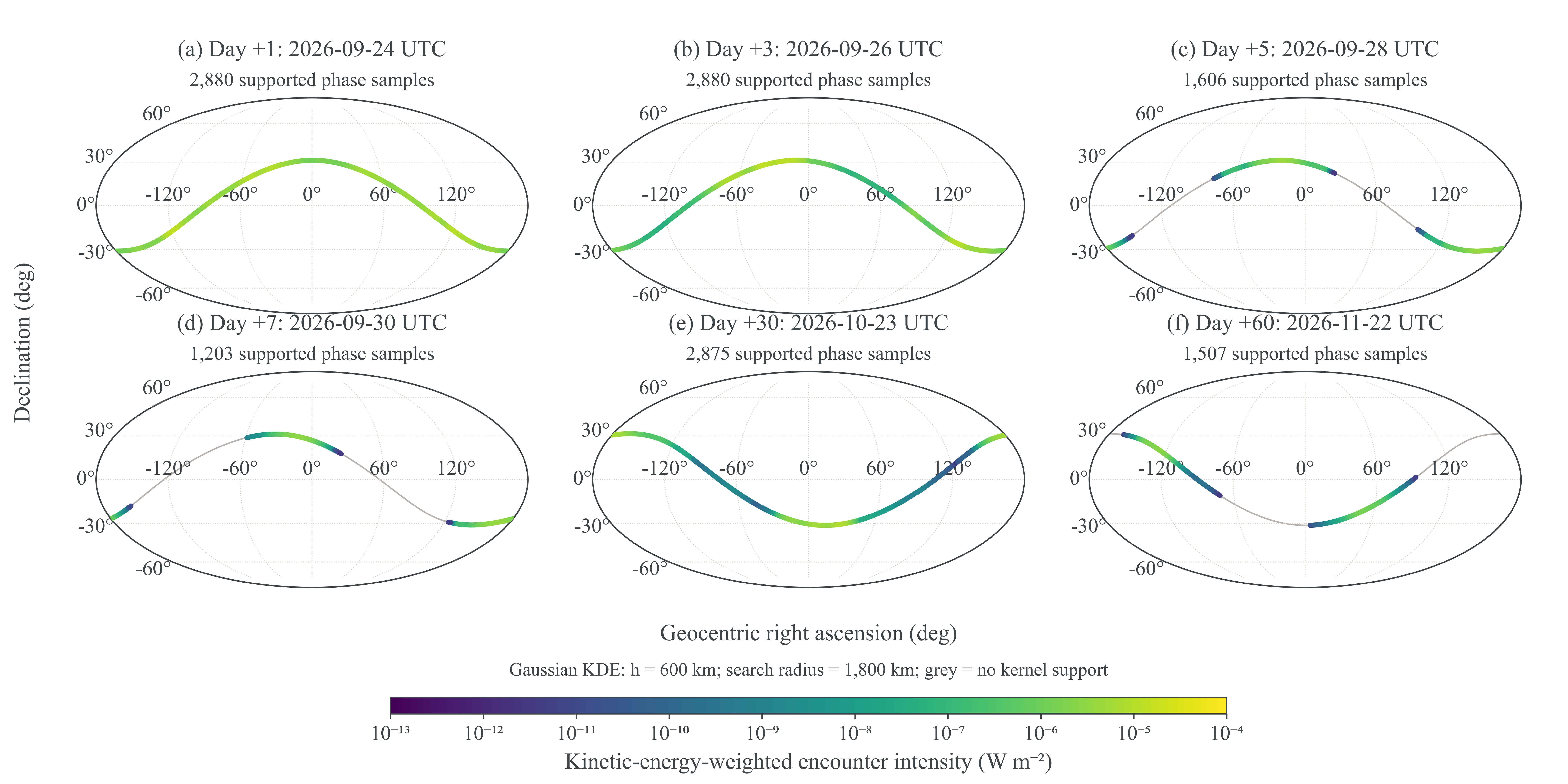}
  \caption{Inertial orbital projections of the kinetic-energy-weighted encounter intensity for Target A on six dates.}
  \label{fig:target_a_kinetic_mollweide}
\end{figure}

As Fig.~\ref{fig:target_a_momentum_mollweide} and Fig.~\ref{fig:target_a_kinetic_mollweide}, similar variations in support arc coverage are observed in the momentum-weighted and kinetic-energy-weighted encounter intensity maps for Target A.

\begin{figure}[h!t]
  \centering
  \includegraphics[width=.95\linewidth]{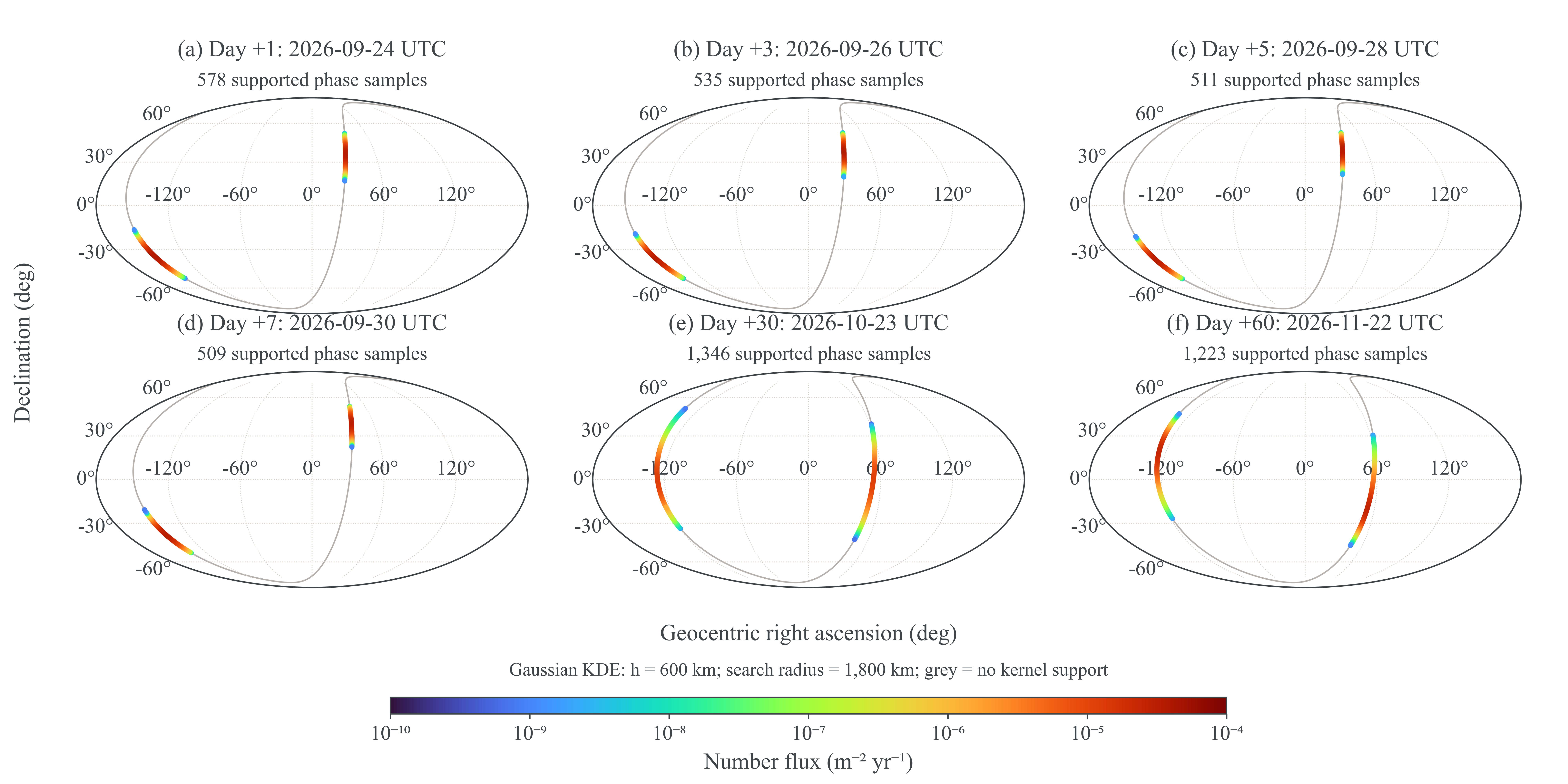}
  \caption{Inertial orbital projections of the number flux for Target A on six dates.}
  \label{fig:target_b_numberflux_mollweide}
\end{figure}

For Target B, as Fig.~\ref{fig:target_b_numberflux_mollweide} the bright spots are primarily confined near the orbit intersection. The relatively short support arcs reflect the characteristic that mean values are lower than peak values. Similarly, peak position shifts result from the combined effects of the debris cloud's phase and precession. 

\begin{figure}[h!t]
  \centering
  \includegraphics[width=.95\linewidth]{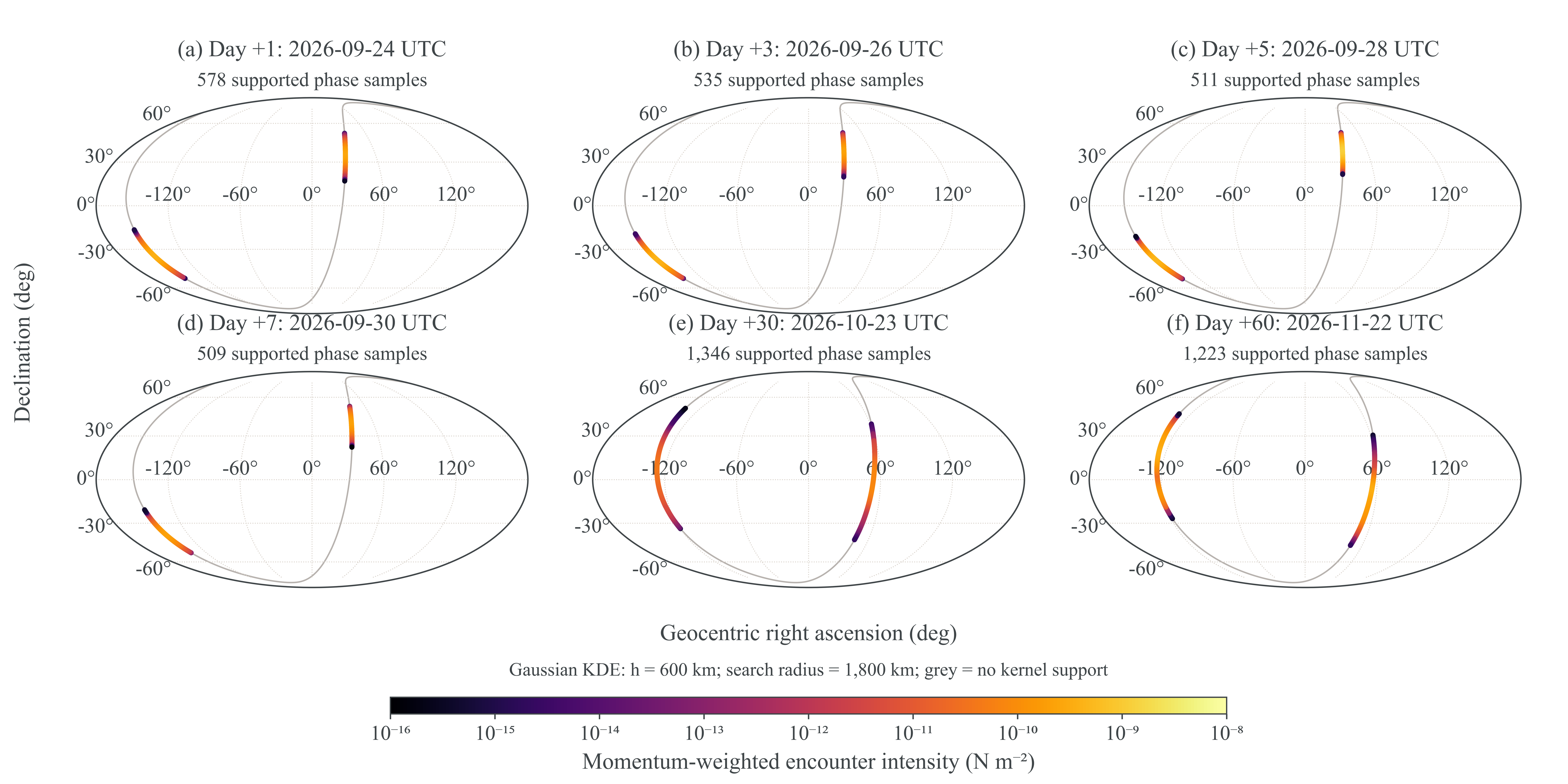}
  \caption{Inertial orbital projections of the momentum-weighted encounter intensity for Target A on six dates.}
  \label{fig:target_b_momentum_mollweide}
\end{figure}

\begin{figure}[h!t]
  \centering
  \includegraphics[width=.95\linewidth]{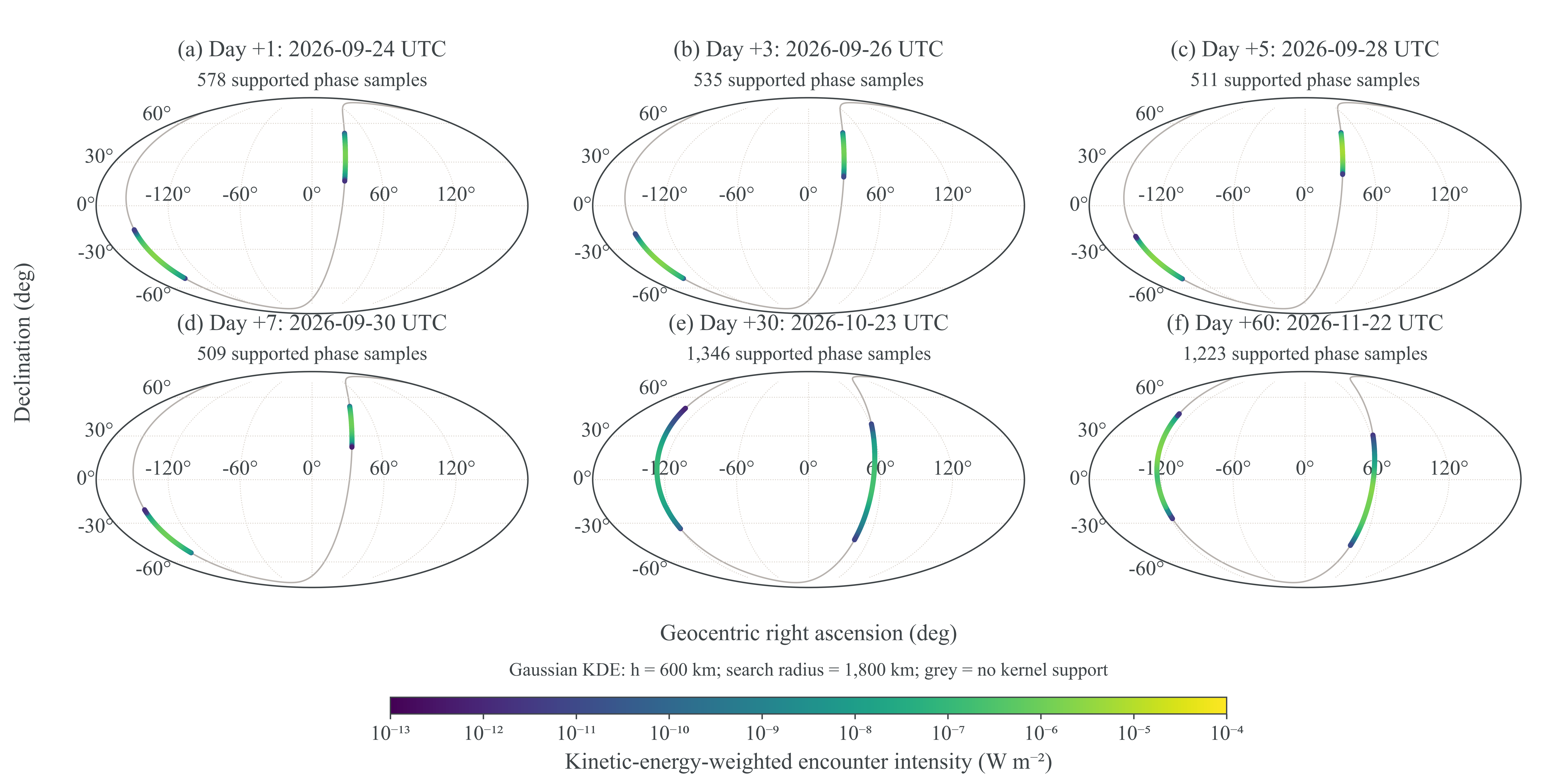}
  \caption{Inertial orbital projections of the kinetic-energy-weighted encounter intensity for Target A on six dates.}
  \label{fig:target_b_kinetic_mollweide}
\end{figure}

As Fig.~\ref{fig:target_b_momentum_mollweide} and Fig.~\ref{fig:target_b_kinetic_mollweide}, the momentum-weighted and kinetic-energy-weighted encounter intensity maps for Target B show a similar confinement of bright spots near the orbit intersection.

The three metrics do not necessarily decrease monotonically as the number of elapsed days from the reference epoch increases. Although the along-track stretching of the debris cloud can reduce the local peak density, inter-event cloud overlap, orbital plane precession, and target position variations can alter the density and mass composition sampled by the target. On day 5, the peak values of both weighted encounter intensities are higher for B than for A; by day 60, however, the average values of both intensities for B are slightly higher than those for A.

\section{Conclusions}
\label{conclusions}

This study applies back-propagation for event attribution, specifically targeting multiple breakup events of a single primary satellite occurring at different epochs. The attribution model is further refined to account for secondary debris separation. Using publicly available data, the attribution analysis is performed for the YAOGAN 50 02 satellite and its 62 cataloged debris. A separation boundary of 30 km (i.e., the distance between the back-propagated debris and the primary satellite) is applied, yielding nine candidate separation events at distinct epochs. Because three of these events involve secondary separation, this effect must be considered when attributing the cataloged debris.

Assuming these nine candidate events occurred, their breakup evolution is then simulated, and two satellites are designated as target spacecraft to evaluate the debris cloud flux.

The present results indicate that the hypothesis of a single instantaneous breakup for all debris is inadequate. Instead, the breakup of YAOGAN 50 02 likely involved multiple events at different epochs, accompanied by secondary debris separation. A plausible mechanism consistent with these observations (i.e., no significant jumps in the primary satellite's TLE, batch entries of debris into the catalog, and the attribution results) is that a meteoroid or small debris impact initially damages the surface coating. Subsequent thermal cycling, structural fatigue, or localized material failure then triggers the gradual release of debris. Validating this hypothesis would require integrating data from radar cross-section (RCS) variations, light curves, debris size distributions, orbital plane precession inversion, and independent sensor observations.

Some cataloged debris remain persistently far from the primary satellite throughout the back-propagation process, primarily due to accumulated integration errors and uncertainties in the orbital and force models. Multiple factors can still influence the candidate epochs, including discrepancies between the TLE mean orbit and the instantaneous state, the splicing of historical arcs, unknown primary satellite maneuvers, fixed cataloged area-to-mass ratios, unknown debris masses, assumptions regarding the release mass of generated debris, static atmospheric models, and analytical solar/lunar ephemerides. In particular, active maneuvers of the primary satellite can introduce systematic biases into the relative distance curves, potentially shifting the true breakup epoch earlier or later. Therefore, the candidate epochs derived in this study should be interpreted as geometrically consistent epochs under the given modeling conditions, rather than exact event epochs.

Future work should initially focus on parameter perturbation and model cross-validation. This involves varying release masses and velocity upper bounds, employing at least two atmospheric models, incorporating various perturbations, testing different back-propagation step sizes, and explicitly accounting for primary satellite maneuvers. Subsequently, the candidate epochs should be continuously updated by integrating new TLEs, radar observations, and optical measurements. Finally, upon obtaining the actual orbital and attitude data of the target spacecraft, the current KDE scalar flux should be replaced with time-resolved three-dimensional relative motion and collision probability calculations. Additionally, the possibility of secondary collisions among the debris presents another promising avenue for refining the debris attribution model.

\appendix
\subsection*{Appendix}

\setcounter{table}{0}
\renewcommand{\thetable}{A.\arabic{table}}

\begingroup
\small
\setlength{\tabcolsep}{4pt}
\setlength{\LTleft}{0pt}
\setlength{\LTright}{0pt}
\renewcommand{\arraystretch}{1.10}

\begin{longtable}{
@{}
>{\centering\arraybackslash}
p{\dimexpr0.11\textwidth-\tabcolsep\relax}
>{\raggedleft\arraybackslash}
p{\dimexpr0.17\textwidth-2\tabcolsep\relax}
>{\centering\arraybackslash}
p{\dimexpr0.32\textwidth-2\tabcolsep\relax}
>{\raggedleft\arraybackslash}
p{\dimexpr0.22\textwidth-2\tabcolsep\relax}
>{\raggedleft\arraybackslash}
p{\dimexpr0.18\textwidth-\tabcolsep\relax}
@{}
}

\caption{Individual direct-traceback results for the 62 catalogued debris}
\label{tab:appendix_direct_traceback}\\

\toprule
NORAD ID
& Area-to-mass ratio $(\mathrm{m^2/kg})$
& Candidate UTC
& Distance to the primary satellite $(\mathrm{km})$
& Relative speed $(\mathrm{m/s})$ \\
\midrule
\endfirsthead

\multicolumn{5}{c}{Table~\thetable\ (continued)}\\
\toprule
NORAD ID
& Area-to-mass ratio $(\mathrm{m^2/kg})$
& Candidate UTC
& Distance to the primary satellite $(\mathrm{km})$
& Relative speed $(\mathrm{m/s})$ \\
\midrule
\endhead

\midrule
\multicolumn{5}{r}{Continued on the next page}\\
\endfoot

\bottomrule
\endlastfoot

100564 & 0.020000$^{\ast}$ & 2026-08-15 00:06:04.203660 & 4,502.008 & 4,589.478 \\
100565 & 0.020000$^{\ast}$ & 2026-08-15 00:00:15.410636 & 6,249.823 & 6,411.637 \\
100566 & 3.705974 & 2026-08-15 00:04:21.394888 & 4,207.967 & 4,328.718 \\
100567 & 3.357427 & 2026-09-03 04:38:16.812956$^{\dagger}$ & 1,624.618 & 1,676.968 \\
100568 & 3.044401 & 2026-09-02 20:13:15.943312$^{\dagger}$ & 7,726.428 & 7,916.725 \\
100569 & 2.517423 & 2026-09-03 02:59:58.304817$^{\dagger}$ & 4,068.337 & 4,139.833 \\
100570 & 2.602105 & 2026-08-31 12:46:13.208579 & 43.525 & 99.113 \\
100571 & 3.232091 & 2026-09-01 18:18:32.062164$^{\dagger}$ & 9,447.294 & 9,594.085 \\
100572 & 3.528320 & 2026-08-14 23:57:22.068497 & 7,880.064 & 8,030.436 \\
100573 & 2.306266 & 2026-08-15 00:01:47.976897 & 7,485.988 & 7,602.016 \\
100574 & 3.033058 & 2026-09-03 03:15:41.813560$^{\dagger}$ & 10,026.080 & 10,178.130 \\
100575 & 3.188783 & 2026-08-14 23:53:51.284784 & 9,888.846 & 10,079.580 \\
100576 & 0.020000$^{\ast}$ & 2026-08-29 22:45:22.302274 & 42.264 & 835.865 \\
100577 & 0.775941 & 2026-08-18 23:25:38.575174 & 111.203 & 380.619 \\
100578 & 3.525387 & 2026-08-16 22:51:25.123492 & 12.601 & 669.134 \\
100579 & 0.923162 & 2026-08-21 10:15:18.261678 & 244.142 & 652.085 \\
100580 & 0.992007 & 2026-08-30 07:25:11.876938 & 68.916 & 776.033 \\
100581 & 0.891269 & 2026-09-02 04:44:29.342288 & 54.989 & 836.641 \\
100582 & 2.649170 & 2026-08-18 14:42:53.216456 & 34.626 & 532.659 \\
100583 & 0.904083 & 2026-09-02 04:44:50.569037 & 70.118 & 345.176 \\
100584 & 2.690434 & 2026-08-21 17:15:46.367030 & 144.128 & 465.053 \\
100585 & 0.562265 & 2026-08-21 03:23:34.616218 & 133.360 & 436.274 \\
100586 & 3.819984 & 2026-08-29 09:46:00.584076 & 44.394 & 530.350 \\
100587 & 2.303716 & 2026-09-01 16:37:10.316171 & 49.451 & 618.518 \\
100588 & 1.132870 & 2026-08-30 23:01:14.610059 & 205.446 & 700.417 \\
100589 & 3.363154 & 2026-08-19 14:59:26.348819 & 56.071 & 358.769 \\
100590 & 3.417293 & 2026-08-21 04:13:13.461944 & 32.038 & 349.091 \\
100591 & 1.550142 & 2026-08-24 04:06:30.881333 & 113.823 & 367.110 \\
100592 & 1.900185 & 2026-09-01 18:20:51.809963 & 57.751 & 753.763 \\
100593 & 0.368111 & 2026-08-31 16:21:03.561788 & 81.628 & 160.815 \\
100594 & 2.627107 & 2026-08-23 02:09:42.716609 & 52.534 & 84.375 \\
100595 & 3.530681 & 2026-08-22 13:08:35.126489 & 79.326 & 193.818 \\
100596 & 3.647183 & 2026-08-19 08:54:37.196930 & 88.439 & 194.272 \\
100597 & 0.020000$^{\ast}$ & 2026-08-16 05:32:14.966734 & 75.124 & 323.863 \\
100598 & 3.560851 & 2026-09-02 14:16:14.678673 & 63.929 & 667.929 \\
100599 & 0.020000$^{\ast}$ & 2026-09-02 23:48:21.340109 & 57.495 & 307.533 \\
100600 & 3.419732 & 2026-08-28 12:55:52.880779 & 41.814 & 146.794 \\
100601 & 1.812334 & 2026-08-17 05:48:27.848720 & 65.460 & 275.862 \\
100602 & 2.021597 & 2026-08-31 18:57:15.059146 & 24.724 & 396.108 \\
100603 & 2.923839 & 2026-08-22 14:05:25.934143 & 78.295 & 131.992 \\
100604 & 2.344794 & 2026-08-26 20:14:01.091536 & 81.232 & 287.008 \\
100605 & 4.869895 & 2026-08-21 17:06:29.199618 & 24.797 & 76.548 \\
100606 & 3.328428 & 2026-08-20 20:08:45.290141 & 54.199 & 75.538 \\
100803 & 3.295112 & 2026-09-09 00:24:37.449088 & 18.264 & 149.239 \\
100804 & 0.530885 & 2026-09-09 23:00:37.598996 & 122.627 & 611.924 \\
100805 & 1.638127 & 2026-08-20 08:18:11.088548 & 79.612 & 342.425 \\
100806 & 3.388241 & 2026-08-27 21:22:02.897720 & 22.999 & 405.034 \\
100807 & 0.020000$^{\ast}$ & 2026-09-08 20:10:16.297076 & 62.274 & 450.629 \\
100808 & 0.946079 & 2026-08-21 15:29:12.841997 & 111.336 & 351.128 \\
100809 & 2.560852 & 2026-09-02 18:36:02.495747 & 20.615 & 418.906 \\
100810 & 3.910401 & 2026-09-11 20:03:41.276742 & 29.752 & 724.141 \\
100811 & 0.566390 & 2026-09-08 01:57:05.811114 & 61.543 & 555.357 \\
100812 & 2.193310 & 2026-09-07 19:01:27.249921 & 63.291 & 557.014 \\
100813 & 2.397836 & 2026-09-04 00:02:47.240115 & 72.309 & 532.170 \\
100814 & 0.020000$^{\ast}$ & 2026-09-09 21:16:10.656795 & 48.000 & 294.396 \\
100815 & 3.643906 & 2026-09-13 12:46:48.480864 & 57.391 & 411.034 \\
100816 & 2.452717 & 2026-09-08 19:15:30.561922 & 83.310 & 340.507 \\
100817 & 3.518729 & 2026-08-20 09:05:10.704321 & 40.712 & 123.401 \\
100818 & 3.943280 & 2026-08-20 15:58:45.052761 & 67.968 & 125.375 \\
100819 & 0.020000$^{\ast}$ & 2026-09-13 20:37:15.258914 & 98.190 & 346.715 \\
100820 & 2.718814 & 2026-09-16 14:24:38.791766 & 48.779 & 130.451 \\
100821 & 3.049213 & 2026-09-07 00:49:52.722311 & 66.708 & 214.295 \\

\end{longtable}

\endgroup

\begingroup
\small
\linespread{1.0}\selectfont
\setlength{\tabcolsep}{3pt}
\setlength{\LTleft}{0pt}
\setlength{\LTright}{0pt}
\renewcommand{\arraystretch}{1.15}

\begin{longtable}{
@{}
>{\centering\arraybackslash}
p{\dimexpr0.07\textwidth-\tabcolsep\relax}
>{\centering\arraybackslash}
p{\dimexpr0.18\textwidth-2\tabcolsep\relax}
>{\centering\arraybackslash}
p{\dimexpr0.22\textwidth-2\tabcolsep\relax}
>{\raggedleft\arraybackslash}
p{\dimexpr0.15\textwidth-2\tabcolsep\relax}
>{\raggedleft\arraybackslash}
p{\dimexpr0.14\textwidth-2\tabcolsep\relax}
>{\raggedleft\arraybackslash}
p{\dimexpr0.12\textwidth-2\tabcolsep\relax}
>{\raggedleft\arraybackslash}
p{\dimexpr0.12\textwidth-\tabcolsep\relax}
@{}
}

\caption{Best conditional parent solutions for the 17 debris pairs}
\label{tab:appendix_parent_solutions}\\

\toprule
ID
& NORAD IDs
& Parent closest approach UTC (2026)
& Parent distance to the primary satellite $(\mathrm{km})$
& Relative speed $(\mathrm{m/s})$
& Parent $A/m$ $(\mathrm{m^2/kg})$
& First debris mass fraction \\
\midrule
\endfirsthead

\multicolumn{7}{c}{Table~\thetable\ (continued)}\\
\toprule
ID
& NORAD IDs
& Parent closest approach UTC (2026)
& Parent distance to the primary satellite $(\mathrm{km})$
& Relative speed $(\mathrm{m/s})$
& Parent $A/m$ $(\mathrm{m^2/kg})$
& First debris mass fraction \\
\midrule
\endhead

\midrule
\multicolumn{7}{r}{Continued on the next page}\\
\endfoot

\bottomrule
\endlastfoot

P01 & 100565 / 100575 & 08-14 23:59:21.513
    & 6,748.044 & 6,911.706 & 0.002 & 0.75 \\

P02 & 100601 / 100606 & 08-16 00:19:45.590
    & 26.565 & 198.701 & 0.020 & 0.75 \\

P03 & 100567 / 100569 & 08-21 11:58:06.940
    & 13,982.900 & 14,192.070 & 0.002 & 0.75 \\

P04 & 100572 / 100573 & 08-15 00:00:23.259
    & 7,564.194 & 7,687.933 & 0.002 & 0.25 \\

P05 & 100605 / 100806 & 08-21 19:43:15.743
    & 66.326 & 153.146 & 2.000 & 0.75 \\

P06 & 100565 / 100572 & 08-14 23:59:33.020
    & 6,644.963 & 6,803.892 & 0.002 & 0.75 \\

P07 & 100814 / 100819 & 08-14 23:44:43.246
    & 12,153.790 & 12,475.990 & 0.002 & 0.75 \\

P08 & 100583 / 100591 & 08-17 09:15:43.054
    & 83.164 & 238.650 & 2.000 & 0.75 \\

P09 & 100590 / 100812 & 08-21 15:29:06.671
    & 16.281 & 335.576 & 0.200 & 0.50 \\

P10 & 100808 / 100811 & 09-02 09:55:36.135
    & 39.382 & 485.852 & 0.200 & 0.25 \\

P11 & 100819 / 100821 & 08-14 23:44:22.934
    & 12,977.484 & 13,312.848 & 0.002 & 0.75 \\

P12 & 100568 / 100571 & 08-14 23:49:50.575
    & 11,831.245 & 12,032.663 & 0.002 & 0.75 \\

P13 & 100585 / 100592 & 08-17 00:36:32.094
    & 78.183 & 395.383 & 0.200 & 0.75 \\

P14 & 100571 / 100803 & 08-31 21:34:24.590
    & 10,188.780 & 10,391.496 & 0.002 & 0.25 \\

P15 & 100589 / 100804 & 08-19 23:38:20.243
    & 55.235 & 333.857 & 2.000 & 0.50 \\

P16 & 100807 / 100812 & 08-20 10:04:44.194
    & 95.274 & 271.628 & 0.200 & 0.75 \\

P17 & 100806 / 100811 & 08-16 08:58:22.574
    & 4.560 & 252.917 & 0.200 & 0.75 \\

\end{longtable}
\endgroup

\subsection*{Acknowledgements}
\label{acknowledgements}

The authors are grateful to the National Key Laboratory of Space System Operation and Control for providing essential support through their state-of-the-art facilities. This work is supported by the National Science and Technology Major Project (China) (2022ZD0117301) and Top Innovation Team Projects (China) (No. 2022-901).

\subsection*{Declaration of competing interest}

The authors have no competing interests to declare that are relevant to
the content of this article.

\section*{References}

\bibliographystyle{unsrtnat}
\bibliography{refs}

\begin{thebibliography}{21}
\providecommand{\natexlab}[1]{#1}
\providecommand{\url}[1]{\texttt{#1}}
\expandafter\ifx\csname urlstyle\endcsname\relax
  \providecommand{\doi}[1]{doi: #1}\else
  \providecommand{\doi}{doi: \begingroup \urlstyle{rm}\Url}\fi

\bibitem[Qi et~al.(2024)Qi, Zhang, Jiang, and Zhong]{qi2024dynamic}
Rui Qi, Yang Zhang, Heng Jiang, and Rui Zhong.
\newblock Dynamic analysis of tethered defunct satellites with solar panels.
\newblock \emph{Astrodynamics}, 8\penalty0 (2):\penalty0 297--309, 2024.

\bibitem[Zhang et~al.(2023)Zhang, Wang, Cui, Zhao, and Chen]{zhang2023self}
Wei Zhang, Xiuhong Wang, Wen Cui, Zhi Zhao, and Sirui Chen.
\newblock Self-induced collision risk of the starlink constellation based on
  long-term orbital evolution analysis.
\newblock \emph{Astrodynamics}, 7\penalty0 (4):\penalty0 445--453, 2023.

\bibitem[Lifson et~al.(2022)Lifson, D’Ambrosio, Arnas, and
  Linares]{lifson2022many}
Miles Lifson, Andrea D’Ambrosio, David Arnas, and Richard Linares.
\newblock How many satellites can we fit in low earth orbit?: Capacity
  integrating risk-based and intrinsic methods.
\newblock In \emph{Astrodynamics Specialist Conference}, pages 1--19. AMOS
  conference, 2022.

\bibitem[Liu et~al.(2026)Liu, Yulei, Hu, Pang, Chi, Cao, and
  Zhiyu]{liu2026spacecraft}
Yuyan Liu, Fu~Yulei, Diqi Hu, Baojun Pang, Runqiang Chi, Wuxiong Cao, and Kang
  Zhiyu.
\newblock Spacecraft system-level survivability assessment method considering
  secondary debris cloud damage.
\newblock \emph{Space: Science \& Technology}, 2026.

\bibitem[Wang et~al.(2021)Wang, Jin, and Rui]{wang2021dynamic}
Qingtao Wang, Dongping Jin, and Xiaoting Rui.
\newblock Dynamic simulation of space debris cloud capture using the tethered
  net.
\newblock \emph{Space: Science \& Technology}, 2021.

\bibitem[Wu et~al.(2023)Wu, Han, Chi, Zheng, and Zhang]{wu2023catastrophic}
Jiangkai Wu, Zengyao Han, Runqiang Chi, Shigui Zheng, and Yong Zhang.
\newblock Catastrophic failure assessment of sealed cabin for ultra large
  manned spacecraft in m/od environment.
\newblock \emph{Space: Science \& Technology}, 3:\penalty0 0022, 2023.

\bibitem[Alfano et~al.(2020)Alfano, Oltrogge, and Shepperd]{alfano2020leo}
Salvatore Alfano, Daniel~L Oltrogge, and Ryan Shepperd.
\newblock Leo constellation encounter and collision rate estimation: An update.
\newblock In \emph{Proceedings of the 2nd IAA Conference on Space Situational
  Awareness (ICSSA)}, 2020.

\bibitem[{ESA Space Debris Office}(2026)]{ESA_Space_Environment_2026}
{ESA Space Debris Office}.
\newblock Esa's annual space environment report.
\newblock Technical report, European Space Agency, January 2026.
\newblock URL
  \url{https://www.sdo.esoc.esa.int/environment_report/Space_Environment_Report_latest.pdf}.

\bibitem[Kessler et~al.(2010)Kessler, Johnson, Liou, and
  Matney]{kessler2010kessler}
Donald~J Kessler, Nicholas~L Johnson, JC~Liou, and Mark Matney.
\newblock The kessler syndrome: implications to future space operations.
\newblock \emph{Advances in the Astronautical Sciences}, 137\penalty0
  (8):\penalty0 2010, 2010.

\bibitem[Wang et~al.(2022)Wang, Li, Mu, Hao, Zhu, and Hu]{wang2022research}
Beichao Wang, Shuang Li, Jinzhen Mu, Xiaolong Hao, Wenshan Zhu, and Jiaqian Hu.
\newblock Research advancements in key technologies for space-based situational
  awareness.
\newblock \emph{Space: Science \& Technology}, 2022.

\bibitem[Dimare et~al.(2019)Dimare, Cicalò, Rossi, Alessi, and
  Valsecchi]{Dimare2019InOrbit}
Linda Dimare, Stefano Cicalò, Alessandro Rossi, Elisa~Maria Alessi, and
  Giovanni~B. Valsecchi.
\newblock In-orbit fragmentation characterization and parent bodies
  identification by means of orbital distances.
\newblock In \emph{Proceedings of the First International Orbital Debris
  Conference}, volume 2109, page 6007, Sugar Land, Texas, USA, 2019. Lunar and
  Planetary Institute.
\newblock LPI Contribution No. 2109.

\bibitem[Celletti et~al.(2022)Celletti, Pucacco, and
  Vartolomei]{Celletti2022ProperElements}
Alessandra Celletti, Giuseppe Pucacco, and Tudor Vartolomei.
\newblock Proper elements for space debris.
\newblock \emph{Celestial Mechanics and Dynamical Astronomy}, 134\penalty0
  (2):\penalty0 11, 2022.
\newblock \doi{10.1007/s10569-022-10064-w}.

\bibitem[Celletti et~al.(2021)Celletti, Pucacco, and
  Vartolomei]{Celletti2021Reconnecting}
Alessandra Celletti, Giuseppe Pucacco, and Tudor Vartolomei.
\newblock Reconnecting groups of space debris to their parent body through
  proper elements.
\newblock \emph{Scientific Reports}, 11\penalty0 (1):\penalty0 22676, 2021.
\newblock \doi{10.1038/s41598-021-02010-x}.

\bibitem[Muciaccia et~al.(2025)Muciaccia, Romano, Trisolini, and
  Colombo]{MUCIACCIA2025875}
Andrea Muciaccia, Matteo Romano, Mirko Trisolini, and Camilla Colombo.
\newblock Reconstruction of in-orbit breakup events over the long term.
\newblock \emph{Acta Astronautica}, 228:\penalty0 875--885, 2025.
\newblock ISSN 0094-5765.
\newblock \doi{https://doi.org/10.1016/j.actaastro.2024.12.053}.
\newblock URL
  \url{https://www.sciencedirect.com/science/article/pii/S0094576524008026}.

\bibitem[Liu et~al.(2023)Liu, Jiang, Li, Huyan, and
  Wang]{Liu2023DeterminingOrigins}
Yongjie Liu, Yu~Jiang, Hengnian Li, Zongbo Huyan, and Hongchao Wang.
\newblock Determining origins of satellite breakup events in leo region.
\newblock \emph{Astrodynamics}, 7\penalty0 (4):\penalty0 465--476, 2023.
\newblock \doi{10.1007/s42064-023-0182-4}.

\bibitem[Tanahashi et~al.(2024)Tanahashi, Chen, Yoshimura, and
  Hanada]{TANAHASHI2024449}
Mahiro Tanahashi, Hongru Chen, Yasuhiro Yoshimura, and Toshiya Hanada.
\newblock Origin identification of sub-millimeter-sized debris from in-situ
  debris measurements.
\newblock \emph{Acta Astronautica}, 215:\penalty0 449--454, 2024.
\newblock ISSN 0094-5765.
\newblock \doi{https://doi.org/10.1016/j.actaastro.2023.12.038}.
\newblock URL
  \url{https://www.sciencedirect.com/science/article/pii/S0094576523006689}.

\bibitem[Barrio and Serrano(2008)]{barrio2008performance}
Roberto Barrio and Sergio Serrano.
\newblock Performance of perturbation methods on orbit prediction.
\newblock \emph{Mathematical and computer modelling}, 48\penalty0
  (3-4):\penalty0 594--600, 2008.

\bibitem[Koç and Önder Efe(2026)]{11738587}
Ahmet~Burak Koç and Mehmet Önder Efe.
\newblock Onboard orbit determination with inter-satellite range measurements.
\newblock \emph{IEEE Access}, 14:\penalty0 159137--159150, 2026.
\newblock \doi{10.1109/ACCESS.2026.3743831}.

\bibitem[Vallado(2013)]{2013Errata}
D.~A. Vallado.
\newblock Errata for fundamentals of astrodynamics and applications, 4th ed.
\newblock \emph{nitrogen in the marine environment}, 2013.

\bibitem[JOH(2001)]{JOHNSON20011377}
Nasa's new breakup model of evolve 4.0.
\newblock \emph{Advances in Space Research}, 28\penalty0 (9):\penalty0
  1377--1384, 2001.
\newblock ISSN 0273-1177.
\newblock \doi{https://doi.org/10.1016/S0273-1177(01)00423-9}.
\newblock URL
  \url{https://www.sciencedirect.com/science/article/pii/S0273117701004239}.

\bibitem[Jiang(2020)]{2020Debris}
Yu~Jiang.
\newblock Debris cloud of india anti-satellite test to microsat-r satellite.
\newblock \emph{Heliyon}, 6\penalty0 (8):\penalty0 e04692, 2020.

\end{thebibliography}

\vspace*{2.6em}
\subsection*{Graphical table of contents}

\begin{figure}[h!t]
  \centering
  \includegraphics[width=.95\linewidth]{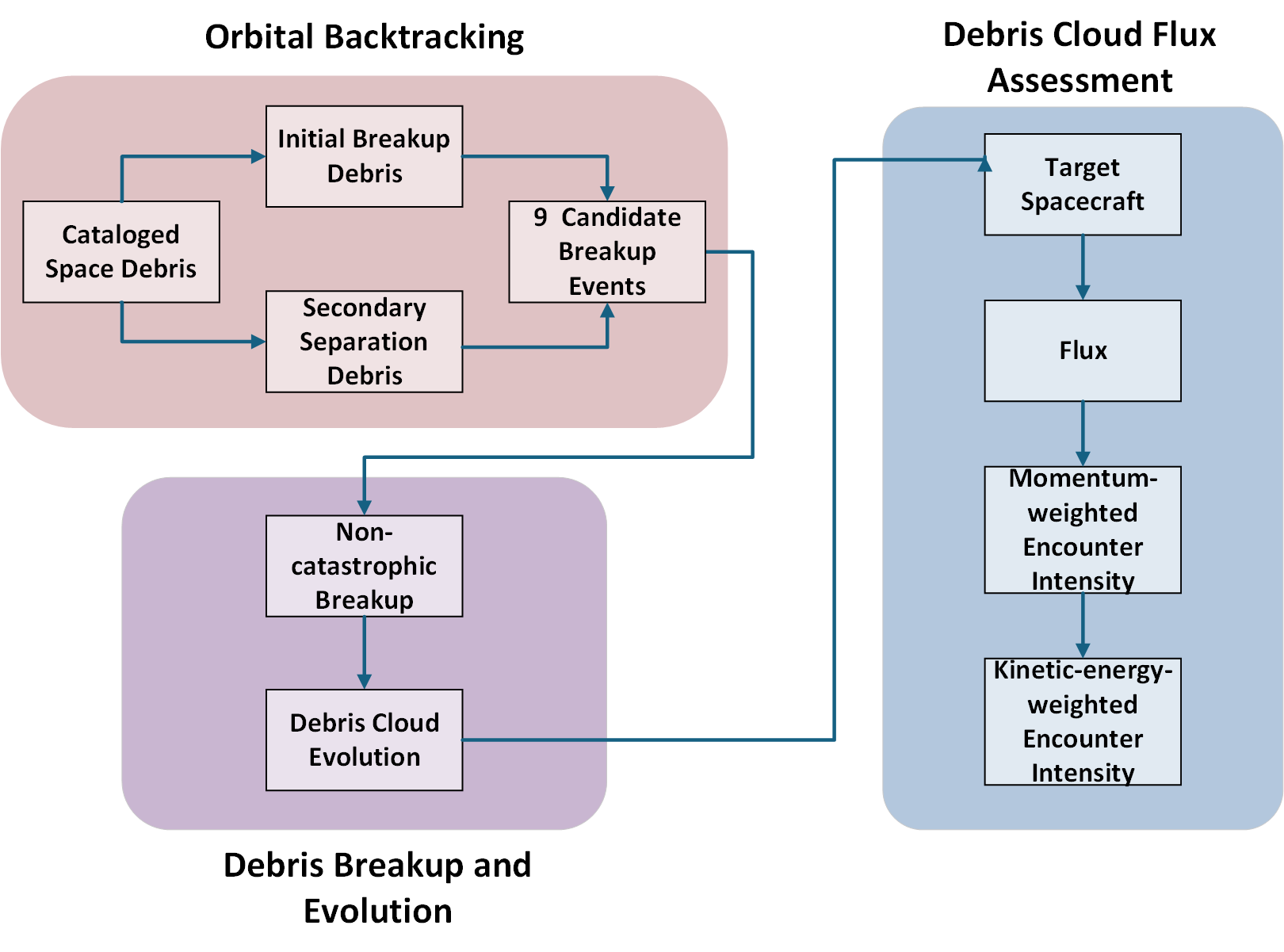}
  \caption{The graph for the table of contents}
  \label{fig:graph_for_the_table_of_contents}
\end{figure}

This study develops an integrated analytical framework covering debris attribution, debris cloud generation and evolution, and flux assessment. Specifically, the concepts of momentum-weighted and kinetic-energy-weighted encounter intensities are introduced into the flux assessment.

\subsection*{Tool Use}

To ensure reproducibility, we established a uniform computational environment for all numerical integrations in this study. All simulations were executed on a workstation running the Windows 11 Home (Chinese version) operating system. The hardware setup features a 13th Gen Intel(R) Core(TM) i9-13980HX CPU (2.20 GHz). Furthermore, all algorithm implementations and tests were conducted using Visual Studio Code and MATLAB. 

Regarding the use of AI tools, we utilized DeepSeek for grammar checking and language polishing of the manuscript. Additionally, DeepSeek was used to assist in writing and debugging portions of the code. After using this tool, we reviewed and verified all the generated text and code, and take full responsibility for the content of this work.

\end{document}